\documentclass[twocolumn, twocolappendix]{aastex702}
\usepackage{amsmath}
\usepackage{enumitem}
\usepackage{newtxtext,newtxmath}
\usepackage{anyfontsize}
\usepackage{multirow}
\usepackage{latexml}
\usepackage{needspace}
\iflatexml\else
\makeatletter
\let\orig@startsection\@startsection
\def\pdf@needspace#1{\par\penalty\z@\begingroup\dimen@#1\dimen@ii\pagegoal\advance\dimen@ii-\pagetotal\ifdim\dimen@>\dimen@ii\ifdim\dimen@ii>\z@\vfil\fi\penalty-\@M\fi\endgroup}
\def\@startsection#1#2{\ifnum#2<4 \if@nobreak\else\ifnum#2=1 \pdf@needspace{8\baselineskip}\else\pdf@needspace{5\baselineskip}\fi\fi\fi\orig@startsection{#1}{#2}}
\let\orig@appendix\appendix
\def\appendix{\pdf@needspace{10\baselineskip}\orig@appendix}
\let\orig@thebibliography\thebibliography
\def\thebibliography{\pdf@needspace{6\baselineskip}\orig@thebibliography}
\makeatother
\fi
\makeatletter
\long\def\@makefntext#1{\hsize\columnwidth\parindent\z@\noindent\llap{\@makefnmark\,}#1}
\makeatother

\hypersetup{breaklinks,colorlinks,citecolor=blue,urlcolor=blue,linkcolor=red}

\newcommand{\uatentry}[2]{\href{http://astrothesaurus.org/uat/#2}{#1 (#2)}}
\newcommand{\Msun}{\,M_\odot}

\defcitealias{li_star_2017}{L17}
\defcitealias{li_star_2018}{L18}
\defcitealias{brown_testing_2022}{BG22}
\defcitealias{semenov_how_2025}{S25}
 
\graphicspath{{./}{figures/}}

\shorttitle{\it SCARF}
\shortauthors{\it Chen et al.}

\begin{document}

\title{\vspace{-6mm}SCARF: Simulating clustered star formation in the early galaxies}
\author[0000-0002-5970-2563]{Yingtian Chen}
\affiliation{Department of Astronomy, University of Michigan, 1085 South University, Ann Arbor, MI 48109, USA}
\affiliation{Center for Cosmology and AstroParticle Physics (CCAPP), The Ohio State University, 191 West Woodruff Ave, Columbus, OH 43210, USA}
\affiliation{Department of Astronomy, The Ohio State University, 140 West 18th Ave, Columbus, OH 43210, USA}
\email{chen.15712@osu.edu}
\correspondingauthor{Yingtian Chen}
\email{chen.15712@osu.edu}

\author[0000-0001-9852-9954]{Oleg Y. Gnedin}
\affiliation{Department of Astronomy, University of Michigan, 1085 South University, Ann Arbor, MI 48109, USA}
\email{ognedin@umich.edu}

\author[0000-0002-1253-2763]{Hui Li}
\affiliation{Department of Astronomy, Tsinghua University, Beijing 100084, People's Republic of China}
\email{hliastro@tsinghua.edu.cn}

\author[0000-0002-6648-7136]{Vadim A. Semenov}
\affiliation{Center for Astrophysics $|$ Harvard \& Smithsonian, 60 Garden Street, Cambridge, MA 02138, USA}
\email{vadim.semenov@cfa.harvard.edu}

\author[0000-0002-9716-1868]{Mark Gieles}
\affiliation{ICREA, Passeig Llu\'is Companys 23, E-08010 Barcelona, Spain}
\affiliation{Institut de Ci\`encies del Cosmos, Universitat de Barcelona, Mart\'i i Franqu\`es 1, E-08028 Barcelona, Spain}
\affiliation{Institut d'Estudis Espacials de Catalunya (IEEC), Edifici RDIT, Campus UPC, E-08860 Castelldefels (Barcelona), Spain}
\email{mgieles@icc.ub.edu}

\begin{abstract}\noindent
\textit{James Webb Space Telescope} (\textit{JWST}) observations of lensed galaxies at $z\gtrsim5$ have revealed compact, star cluster-like systems that host majority of the total star formation. Understanding their origin requires simulations that connect cluster growth to the quickly evolving galactic environment. In this work, we present the Simulating Clustered stAR Formation (SCARF) project, a suite of cosmological zoom-in hydrodynamical simulations with a detailed sub-grid model for star cluster formation. The ten simulated galaxies reach stellar masses of $10^{9-10}\Msun$ by $z=5$, typical of \textit{JWST} galaxies at this epoch, covering morphologies from thin disks to giant clumps. Their star formation rates (SFRs) measured on a timescale of 100-Myr reproduce the nearly linear star-forming main sequence. However, the SFR measured over 10-Myr is highly bursty: the scatter rises from about 0.2~dex at $M_\star=10^{10}\Msun$ to about 1~dex at $M_\star=10^8\Msun$. This burstiness reflects the rapid formation of massive clusters (age spread $\lesssim1$~Myr) and their strong feedback on the host galaxy interstellar medium. The resulting initial cluster mass function has a slope of $-2.13\pm0.07$, similar to young clusters in the local Universe and the high-$z$ massive clusters. We find that the cluster formation efficiency rises with the SFR surface density and saturates at around $50\%$, matching observations of both nearby and high-$z$ galaxies. These results suggest that the cluster-dominated star formation seen by \textit{JWST} is a natural outcome of gas-rich environments in the early galaxies, not an exotic mode.
\end{abstract}


\section{Introduction}
\setcounter{footnote}{0}

Recent \textit{James Webb Space Telescope} (\textit{JWST}) observations of strongly lensed systems have begun to resolve compact star-forming structures in galaxies during the first billion years ($z\gtrsim5$) of cosmic history. Example systems include the Sunrise arc \citep{vanzella_jwstnircam_2023}, the Firefly Sparkle \citep{mowla_formation_2024}, the Cosmic Gems \citep{adamo_bound_2024}, the Cosmic Grapes \citep{fujimoto_primordial_2025}, the Bullet Cluster Arc \citep{bradac_star_2025}, and the Misty Moons \citep{nakane_venus_2026}. Their compactness reveals that early star formation was highly clustered, with several systems showing inferred masses, sizes, and ages consistent with star clusters \citep{vanzella_jwstnircam_2023,adamo_bound_2024,messa_jwst_2026}.
Their properties are similar to those of young massive clusters in nearby galaxies, indicating that cluster formation across cosmic time may be governed by similar physical processes \citep[e.g.,][]{adamo_star_2020-1}. These high-$z$ systems therefore offer a new opportunity to study the progenitors of present-day globular clusters (GCs), while testing cluster formation theories under extreme conditions (e.g., high star formation rate (SFR) surface density) that are unusual in the local Universe.

Despite these similarities, clusters in some early galaxies account for a much higher fraction ($\sim50\%$) of the host galaxy's stellar mass and ultraviolet (UV) luminosity than those in nearby quiescent galaxies \citep[$\sim 0.1\%$, see][]{adamo_bound_2024,mowla_formation_2024,vanzella_z_2025,nakane_venus_2026}. This suggests that bound clusters may dominate early star formation. Similarly high cluster formation efficiency (CFE) also occurs in nearby starburst galaxies, indicating that the conditions within galaxies, rather than redshift alone, may drive this difference \citep{adamo_probing_2011,adamo_star_2020}. This raises a central question: \textit{which physical processes determine the fraction of stars that form in bound clusters?} If the compact systems observed in the early galaxies are indeed typical progenitors of present-day GCs, we also need to explain the much smaller stellar mass fractions in surviving GCs. Connecting these populations requires understanding both the conditions of cluster formation and the subsequent effects of cluster disruption in galactic environments \citep{krumholz_star_2019,li_star_2019,choksi_origins_2019}.

At present, detailed observations of high-$z$ clusters are restricted to a small number of strongly lensed systems, where limited sensitivity and spatial resolution, uncertainties in lensing models, and degeneracies in spectral energy distribution (SED) modeling affect the inferred cluster properties \citep{vanzella_jwstnircam_2023,claeyssens_star_2023,adamo_bound_2024}. These difficulties make it challenging to perform population studies that directly constrain cluster formation as is done for local universe observations. For example, local observations characterize the mass functions of giant molecular clouds (GMCs) and young clusters, and examine how CFE varies with SFR density \citep{rosolowsky_giant_2021,messa_young_2018,goddard_fraction_2010,adamo_probing_2015}. Studies of resolved stellar populations also constrain internal age and metallicity spreads, and reveal multiple stellar populations within GCs \citep{kudryavtseva_instantaneous_2012,meszaros_homogeneous_2021}. Extending these measurements to early galaxies would provide a window into cluster formation, the interaction between clusters and the surrounding interstellar medium (ISM), and the role of clustered star formation and feedback in galaxy evolution.

These open questions and observational limitations motivate simulations specifically designed to model cluster formation in the early galaxies. Such simulations must connect gas collapse, accretion, and stellar feedback to the global properties of the host galaxy \citep{krumholz_star_2019,adamo_star_2020-1}. A cosmological context is required to capture the gas cycle, galaxy mergers, and tidal field that shape cluster formation and evolution \citep{renaud_origin_2017,li_star_2019}. To distinguish systematic scaling relations from galaxy-to-galaxy variations, modeling multiple galaxies with different assembly histories is also favored. By predicting cluster populations and their observable properties, these simulations can quantify selection bias in existing measurements and guide future observations. Considering the rapidly growing number of compact systems detected by \textit{JWST}, development of such simulations is urgently needed.

Theorists have made substantial progress in approaching this goal. At the scale of individual GMCs, simulations follow gravitational collapse and stellar feedback to determine how gas properties regulate star formation efficiency (SFE) and the fraction of stars that remain bound \citep{li_disruption_2019,grudic_model_2021,chen_effects_2021}. Simulations with sub-$M_\odot$ resolution resolve individual stars, allowing cluster assembly and internal stellar dynamics to emerge directly from the calculation \citep{grudic_starforge_2021,grudic_dynamics_2022}. Recent star-by-star simulations extend this approach to dwarf galaxies and include collisional stellar dynamics, connecting cluster formation and early disruption to the surrounding ISM \citep{lahen_griffin_2020,lahen_formation_2025}. At larger scales, cosmological simulations represent clusters with multiple stellar particles, each describing a stellar population rather than an individual star \citep{ma_self-consistent_2020,calura_sub-parsec_2022,calura_siege_2025}.

A complementary approach uses sub-grid models to describe cluster formation within simulations of larger systems. In the models of \citet{pfeffer_e-mosaics_2018,reina-campos_introducing_2022,chen_modeling_2022}, clusters are tagged to existing star particles. Alternatively, \citet{grudic_great_2022} map simulated GMCs onto cluster populations using prescriptions calibrated against cloud-scale simulations. Cluster modeling in these simulations can in principle be programmed as a post-processing model isolated from galaxy formation. Our previous works instead model emerging clusters as sink particles, which continuously accrete gas until stellar feedback terminates star formation self-consistently \citep[][hereafter \citetalias{li_star_2017}, \citetalias{li_star_2018}, and \citetalias{brown_testing_2022}, respectively]{li_star_2017,li_star_2018,brown_testing_2022}. This approach determines cluster properties concurrently with galaxy formation by following the competition between gas accretion and feedback, rather than from prescribed scaling relations. A related model further follows cluster growth through both gas accretion and mergers \citep{reina-campos_star_2025}. Recently, \citet{thompson_star_2026} also represent forming clusters as sink particles in cosmological radiation-hydrodynamics simulations, where cluster growth follows the local gas inflow.

However, existing simulations face a trade-off between resolution and size. Star-by-star simulations require $M_\odot$--scale resolution, and can only focus on individual GMCs or low-mass galaxies. Some zoom-in simulations resolve star clusters in galaxies with stellar masses up to $10^{10}\,M_\odot$, but the computational cost limits the duration and the number of independent galaxies. Large cosmological simulations provide much broader galaxy samples, but do not explicitly model cluster formation and rely instead on post-processing models. Our simulations provide a framework for following cluster growth within a cosmological environment, but our previous Milky Way (MW)-mass targets do not adequately sample the mass range of high-$z$ galaxies observed by \textit{JWST}. The cluster mass functions also truncate at $M\gtrsim10^6\Msun$, underpopulating very massive clusters. These limitations motivate new simulations that include more massive host galaxies with diverse assembly histories, and improved modeling of the physics of massive cluster formation.

In this work, we present the \textbf{Simulating Clustered stAR Formation (SCARF)} project, a new suite of cosmological zoom-in hydrodynamical simulations designed to address these limitations. SCARF follows initial conditions selected to form dark matter (DM) halos with present-day masses $2$--$5$ times that of the MW. The simulated galaxies reach stellar masses $10^{9-10}\Msun$ at $z=5$, with the highest spatial resolution down to $1.5$--$3\,\mathrm{pc}$ in star-forming regions. Building on our previous work, we implement a detailed sub-grid model that follows cluster formation and evolution, with an updated accretion model that promotes more massive cluster formation. We progress these simulations to $z=5$, outputting snapshots with a high cadence every $1$--$5$~Myr. These updates enable studies of the SFR burstiness, the cluster mass function, the environmental dependence of CFE, and variations in cluster populations across galaxies. The suite provides a theoretical framework for interpreting compact stellar systems observed by \textit{JWST}, as well as examining the role of clustered star formation in early galaxy evolution.

The paper is structured as follows. We first describe the physical and numerical setup of our simulations in \S\ref{sec:sim}. Next, we present our results in \S\ref{sec:results}, where we explore both the galaxy-scale star formation properties (\S\ref{sec:sf_results}) and the statistics of clouds and clusters (\S\ref{sec:clouds_and_clusters}). In \S\ref{sec:discussion}, we discuss the effects of alternative star formation settings (\S\ref{sec:eff_models}), the origin of star formation burstiness (\S\ref{sec:burstiness}), and the recent work with similar goals (\S\ref{sec:comparison}). Finally, we summarize our findings in \S\ref{sec:summary}.

\section{Simulation setup}
\label{sec:sim}

\subsection{The ART code}

We perform our simulations with the cosmological $N$-body and hydrodynamics code, Adaptive Refinement Tree \citep[ART,][]{kravtsov_adaptive_1997,kravtsov_high-resolution_1999,kravtsov_constrained_2002,rudd_effects_2008,gnedin_environmental_2011}, which employs the adaptive mesh refinement technique to increase both the spatial and time resolution in selected regions of interest. ART includes the Optically Thin Variable Eddington Tensor method \citep{gnedin_multi-dimensional_2001,gnedin_cosmic_2014} to model the radiative transfer of ionizing and UV radiation from both stars and the extragalactic background \citep{haardt_new_2011} at runtime. Such prescriptions are important for modeling the galactic ISM and radiative feedback. In addition to the standard physical ingredients of cosmology, $N$-body dynamics, hydrodynamics, and radiative transfer, the ART code also incorporates detailed modeling of gas physics, star formation, and stellar feedback. We describe the relevant physical processes in the following subsections.

\subsection{Gas physics}
\label{sec:gas_physics}

We follow the prescriptions of multiphase gas physics described in \citet[][hereafter \citetalias{semenov_how_2025}]{semenov_how_2025}. Additionally, we follow \citetalias{brown_testing_2022} to track the abundances of heavy elements released by stellar winds of asymptotic giant branch (AGB) stars and supernovae, with important elements (C, N, O, Mg, Al, S, Ca, and Fe, where Al is newly added in this work) traced individually. This enables us to treat gas heating and cooling of hydrogen and helium using a non-equilibrium chemistry network. We calculate the metallicity-dependent part of the heating and cooling functions that vary with the radiation field both in time and space via the approximate method by \citet{gnedin_cooling_2012}. We model dust as a fixed fraction of metals, scaled to MW values\footnote{ART sets the solar metallicity to $0.0199$ and the MW dust-to-gas ratio to $0.01$. The dust-to-metal ratio is thus approximately $0.5$.}, and use dust only for shielding and $\rm H_2$ formation.

Notably, we include the subgrid model for turbulence by \citet{semenov_nonuniversal_2016}, which uses the explicit large-eddy simulation method to compute the unresolved turbulent energy $e_{\rm turb}$. This model splits the spatially resolved turbulence (large eddies) and unresolved turbulence into different hydrodynamical fields. The evolution of $e_{\rm turb}$ is an adiabatic process with additional cascade from resolved scales, decay into thermal energy, turbulence diffusion, and sourcing from stellar feedback.

These prescriptions of gas physics successfully reproduce the multiphase nature of the ISM down to gas temperatures $<100$~K (\citealt{semenov_uv-bright_2025}; \citetalias{semenov_how_2025}). Additional tests by \citet{semenov_nonuniversal_2016,semenov_physical_2017,semenov_how_2018,semenov_what_2019,semenov_spatial_2021,polzin_modeling_2024,polzin_universality_2024} have verified that this model can produce realistic characteristics for star-forming regions in environments similar to the early galaxies. These features are especially important for simulating GMC--scale star formation at high redshifts.

\subsection{Clustered star formation}
\label{sec:sf}

The star formation recipe is based on \citetalias{brown_testing_2022}, where stars form in the densest regions of GMCs in the form of star clusters. Specifically, we seed a star cluster particle in the center of a gas cell when the cell reaches hydrogen number density $n_{\rm H}>10^3\ {\rm cm^{-3}}$ and is the densest within a predefined GMC radius $R_{\rm GMC}$. The particle then grows in mass via accretion from the neighboring gas cells within $R_{\rm GMC}$: 
\begin{equation}
    \dot{M}=\frac{\epsilon_{\rm ff}}{\tau_{\rm ff}}\sum_{R<R_{\rm GMC}}M_{\rm sf}
\end{equation}
where $M_{\rm sf}\equiv V_{\rm intersect}\,\rho_{\rm gas}$ stands for the gas reservoir contributed by a neighboring cell with volume $V_{\rm intersect}$ intersecting the GMC, and $\rho_{\rm gas}$ is the density of all gas species. The numerical implementation of this process is illustrated in Fig.~\ref{fig:cluster_formation_model}. We detail our calculation of $V_{\rm intersect}$ in Appendix~\ref{sec:v_intersect}, where we approximate each cell as an equal-volume sphere and analytically compute its intersection volume with the GMC. Unlike \citetalias{brown_testing_2022}, we no longer restrict star formation to regions with high fractions of molecular H, following \citetalias{semenov_how_2025}.

\begin{figure}
    \centering
    \includegraphics[width=\linewidth]{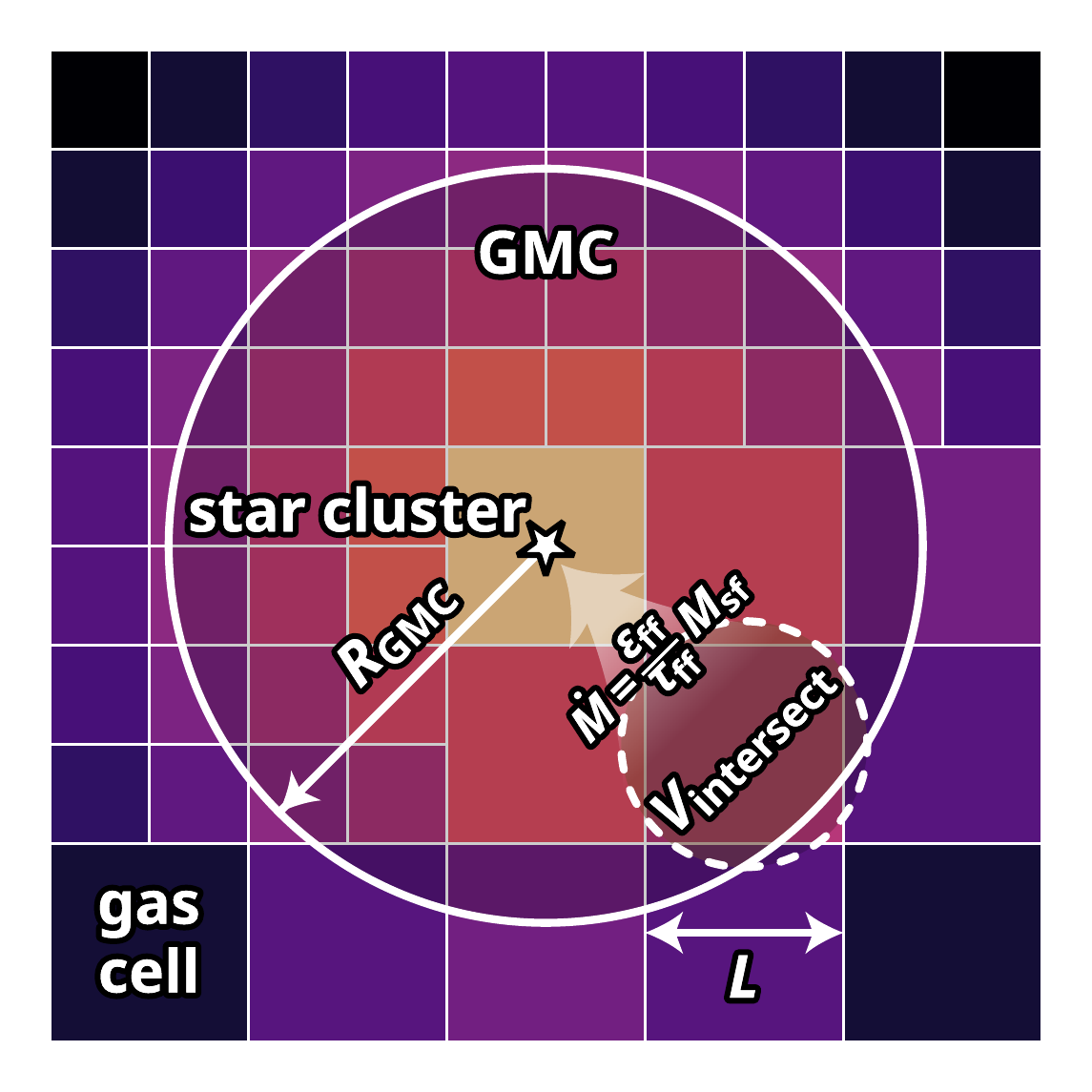}
    \vspace{-1mm}
    \caption{2D sketch of a star-forming GMC overlaid on a grid of gas cells in the ART code. One cell is highlighted to illustrate the accretion process. Note that actual simulations are performed in 3D. Brighter color indicates higher gas density.
    }
    \label{fig:cluster_formation_model}
\end{figure}

The rate of cluster growth is set by $\epsilon_{\rm ff}$, the local SFE per free-fall time $\tau_{\rm ff}$. While \citetalias{brown_testing_2022} adopted constant $\epsilon_{\rm ff}$ across the simulation volume and time, we consider additional cases where it varies depending on the local virial parameter $\alpha_{\rm vir}$ and the turbulence Mach number ${\cal M}$. 

We employ the multi-freefall version of the \citet[][KM]{krumholz_general_2005} model with the analytical expression by \citet{federrath_star_2012},
\begin{equation}
    \epsilon_{\rm ff} = \frac{\epsilon}{2\phi_t}\left[1+{\rm erf}\left(\frac{\sigma_s^2-s_{\rm c}}{\sqrt{2}\sigma_s}\right)\right]\exp\left(\frac{3}{8}\sigma_s^2\right).
\end{equation}
In the case of no magnetic field, the standard deviation of the log-normal gas density distribution is $\sigma_s^2=\ln(1+b^2{\cal M}^2)$, where $b$ describes the forcing of the turbulence. We select $b=0.4$ to represent the stochastic mixture of divergence-free forcing ($b=1/3$) and curl-free forcing ($b=1$). The logarithmic critical density $s_{\rm c}$ is given by $\exp(s_{\rm c}) = (\pi^2/5)\phi_x^2\alpha_{\rm vir}{\cal M}^2$. The local efficiency parameter $\epsilon$ accounts for the reduction of gas accretion due to stellar feedback. We simply set $\epsilon=1$ since the accretion--feedback cycle is already explicitly handled in our simulations (see this section and the following \S\ref{sec:fb}). The remaining two adjustable parameters are set to $(1/\phi_t,\phi_x)=(0.46,0.17)$ as calibrated by \citet{federrath_star_2012} using magnetohydrodynamics simulations. Numerically, we compute the virial parameter as
\begin{equation}
    \alpha_{\rm vir}\equiv\frac{2E_{\rm kin}}{|E_{\rm grav}|}=\frac{5(c_{\rm s}^2+\sigma_{\rm turb}^2)L}{6GM_{\rm cell}}
\end{equation}
which is the virial parameter for a uniform sphere with the radius equal to half the cell size $L$. The sound speed $c_{\rm s}$ accounts for the thermal support, while the turbulence support is described by the unresolved turbulence velocity dispersion $\sigma_{\rm turb}\equiv\sqrt{2e_{\rm turb}/\rho_{\rm gas}}$. We define the turbulence Mach number as the ratio between the turbulence velocity dispersion and the sound speed, ${\cal M} \equiv \sigma_{\rm turb} / c_{\rm s}$.
Unlike \citetalias{brown_testing_2022}, we do not need to apply an upper threshold on $\alpha_{\rm vir}$ because $\epsilon_{\rm ff}$ becomes sufficiently small at $\alpha_{\rm vir}\gtrsim10$.

To examine the influence of different star formation models, we also implement two additional prescriptions of $\epsilon_{\rm ff}$: the \citet[][P12]{padoan_simple_2012} model and constant--$\epsilon_{\rm ff}$ models. We detail this examination in \S\ref{sec:eff_models}.

In previous simulations, we only searched the surrounding $3\times3\times3=27$ cells that intersect the GMC, which limited the GMC size to $R_{\rm GMC}\lesssim 1.5L_{\rm min}$. Here, we improve the recipe using a tree-query algorithm. It first identifies neighboring root cells that contain potential GMC members, then recursively collects leaves within $R_{\rm GMC}$. This allows star clusters to accrete outside the $3\times3\times3$ stencil to any arbitrary $R_{\rm GMC}$. In this work, we set $R_{\rm GMC}=20$~pc, comparable to the natal clouds of massive star clusters $\gtrsim 10^5\Msun$. In \S\ref{sec:clouds_and_clusters}, we show that this setting reproduces the observed initial cluster mass function (ICMF) slope of about $-2$ at these masses.

We pause the growth of a cluster particle when the gas cell that contains this particle does not satisfy the density criterion for star formation. We deactivate the particle if its growth is paused for longer than 1~Myr. Deactivation typically occurs when stellar feedback disrupts the GMC. In rare cases ($\sim0.1\%$), we also deactivate the cluster particle if it has been growing longer than 20~Myr, to prevent unrealistically large age spreads for cluster stars. Varying the pause gap and the maximum duration by $50\%$ does not significantly affect our results. Once a particle is actively growing, we suppress seeding new particles within $R_{\rm GMC}$ until deactivation. This ensures that any smaller clusters that may be forming nearby would get absorbed into the central cluster.

To avoid creating spurious small clusters, we set an additional criterion for star formation that the expected mass of a cluster particle (i.e., the initial SFR times the maximum duration of 20~Myr) must exceed $6000\Msun$. Since the typical age spread of a cluster particle is $<1$~Myr, the criterion effectively only removes clusters below about $300\Msun$.

\newcommand{\TabParams}{%
\begin{table*}
    \centering
    \caption{Summary of parameters used in our simulations}
    \label{tab:parameters}
    \begin{tabular}{lcc}
        \hline\hline
        {\bf Description} & {\bf Symbol} & {\bf Value} \vspace{1mm} \\
        \hline
        \multicolumn{3}{l}{\bf Simulation parameters} \\
        Length of the simulation box & $L_{\rm box}$ & $16\ h^{-1}{\rm cMpc}$ \\
        Length of root cells & $L_{\rm root}$ & $62.5\ h^{-1}{\rm ckpc}$\\
        Initial length of cells in the zoom-in region & $L_{\rm zoom}$ & $7.81\ h^{-1}{\rm ckpc}$\\
        Length of the smallest cells & $L_{\rm min}$ & $1.5$--$3\ {\rm pc}$\\
        Mass of root-level DM particles & $M_{\rm DM,root}$ & $2.61\times10^7\Msun$ \\
        Mass of DM particles in the zoom-in region & $M_{\rm DM,zoom}$ & $5.10\times10^4\Msun$ \\
        Beginning redshift of simulations & $z_{\rm begin}$ & 99 \\
        End redshift of simulations & $z_{\rm end}$ & 5 \vspace{1mm} \\
        \hline
        \multicolumn{3}{l}{\bf Star formation parameters} \\
        Accretion radius of cluster particles & $R_{\rm GMC}$ & $20\ {\rm pc}$ \\
        Boosting parameter for momentum feedback & $f_{\rm boost}$ & 3 \\
        Prescription to determine SFE & $\epsilon_{\rm ff}$ & KM, P12, 1\%, 10\%, 100\% \vspace{1mm} \\
        \hline\hline
    \end{tabular}
    \vspace{2mm}
\end{table*}}
\iflatexml\else\TabParams\fi

High-resolution simulations of isolated GMCs have revealed the hierarchical nature of star cluster formation \citep[e.g.,][]{howard_universal_2018,chen_effects_2021}, with gravitationally bound centers and unbound loose associations on the periphery. Therefore, we also introduce a bound fraction $f_{\rm bound}$ to characterize the actual fraction of stars in the particle in the form of a bound cluster. We employ the empirical scaling relation by \citet{li_disruption_2019} to calculate the initial bound fraction right after the formation of a cluster particle,
\begin{equation}
    f_{\rm bound,0}=f_{\rm s}\left[{\rm erf}\left(\sqrt{\frac{3\epsilon_{\rm int}}{\alpha_\star}}\right) - \sqrt{\frac{12\epsilon_{\rm int}}{\pi\alpha_\star}}\exp\left(-\sqrt{\frac{3\epsilon_{\rm int}}{\alpha_\star}}\right)\right]
    \label{eq:fbound0}
\end{equation}
where $f_{\rm s}=0.94$ and $\alpha_\star=0.48$ are free parameters calibrated on a series of simulations of isolated GMCs. The integrated SFE $\epsilon_{\rm int}$ is defined as the ratio between the mass of the particle and the total baryon mass enclosed by the GMC \citepalias[given by Eq.~(5) of][]{brown_testing_2022}. Since the latter varies over time, we select the maximum GMC mass over the period of time while the particle is active. The bracket in Eq.~(\ref{eq:fbound0}) represents the fraction of a Maxwellian velocity distribution below the escape velocity after gas expulsion, so the bound fraction increases with $\epsilon_{\rm int}$. 

After formation, bound clusters lose some stars in strong tidal fields, and the current bound fraction $f_{\rm bound}$ decreases over time. We upgrade the prescription of tidal disruption to that in \citet{chen_formation_2023}, evolving $f_{\rm bound}$ as
\begin{equation}
    \frac{df_{\rm bound}}{dt} = -\frac{f_{\rm bound}}{t_{\rm tid}}
    \label{eq:tidal}
\end{equation}
where the tidal disruption timescale $t_{\rm tid}$ is based on the parametrization by \citet{gieles_mass-loss_2023},
\begin{equation}
    t_{\rm tid}\equiv 10\ {\rm Gyr}\left(\frac{M_{\rm i}}{2\times 10^5\Msun}\right)^{2/3}\left(\frac{f_{\rm bound}M}{M_{\rm i}}\right)^{4/3}\frac{150\ {\rm Gyr^{-1}}}{\Omega_{\rm tid}}
    \label{eq:t_tid}
\end{equation}
where $M_{\rm i}\equiv f_{\rm bound,0}M$ is the initial mass of the cluster for the purpose of tidal mass loss but after accounting for stellar evolution, and $M$ stands for the total mass of the particle.
\citet{chen_formation_2023} assumed that stellar evolution winds instantaneously reduce the particle mass by 45\%, but here we self-consistently determine $M(t)$ whenever stellar feedback injects mass into the ISM, as described in the next subsection. 

The effective tidal frequency is defined as $\Omega_{\rm tid}^2\equiv\lambda_1-\lambda_3$, where $\lambda_1$ and $\lambda_3$ are the maximum and minimum eigenvalues of the tidal tensor, respectively
\citep{gieles_mass-loss_2023}.

\newcommand{\TabGalaxies}{%
\begin{table*}
    \centering
    \caption{Global properties of the ten galaxies. $M_{\rm h}(z=0)$ is the present-day halo mass in the collisionless runs. All other quantities are measured at $z=5$ for the full production runs. $M_{\rm h}$ is the halo mass of the main halo, taken from the same merger-tree histories shown in Fig.~\ref{fig:mass_evolution}, where $M_{\rm h}(z=5)$ is the historical maximum; $R_{\rm vir}$ is the virial radius; $M_\star$ is the stellar mass from the same histories; ${\rm SFR}_{100}$ is SFR averaged over the last $100\ {\rm Myr}$; and $R_{\rm eff}$ is the stellar half-mass radius projected onto the $X$--$Y$ plane.}
    \label{tab:galaxies}
    \begin{tabular}{ccccccc}
        \hline\hline
        {\bf Galaxy} & $M_{\rm h}(z=0)$ & $M_{\rm h}(z=5)$ & $R_{\rm vir}(z=5)$ & $M_\star(z=5)$ & ${\rm SFR}_{100}(z=5)$ & $R_{\rm eff}(z=5)$ \\
         & $(10^{12}\Msun)$ & $(10^{10}\Msun)$ & (kpc) & $(10^{9}\Msun)$ & $(\Msun\,{\rm yr^{-1}})$ & (pc) \vspace{1mm} \\
        \hline
        \textbf{a} & \multirow{5}{*}{2} & 14.2 & 28.2 & 21.2 & 110.4 & 236 \\
        \textbf{b} &  & 3.1 & 16.9 & 0.5 & 2.9 & 339 \\
        \textbf{c} &  & 7.6 & 22.9 & 2.2 & 12.4 & 455 \\
        \textbf{d} &  & 12.3 & 26.9 & 11.9 & 37.5 & 138 \\
        \textbf{e} &  & 7.7 & 18.7 & 12.2 & 9.4 & 137 \vspace{1mm} \\
        \hline
        \textbf{f} & \multirow{3}{*}{3} & 9.7 & 23.6 & 12.8 & 26.5 & 301 \\
        \textbf{g} &  & 9.8 & 24.8 & 9.7 & 66.6 & 262 \\
        \textbf{h} &  & 4.2 & 18.8 & 1.1 & 6.6 & 307 \vspace{1mm} \\
        \hline
        \textbf{i} & \multirow{2}{*}{5} & 6.0 & 21.1 & 7.3 & 19.3 & 134 \\
        \textbf{j} &  & 9.6 & 24.7 & 9.3 & 47.9 & 262 \vspace{1mm} \\
        \hline\hline
    \end{tabular}
    \vspace{2mm}
\end{table*}}
\iflatexml\else\TabGalaxies\fi

\subsection{Stellar feedback}
\label{sec:fb}

Our prescriptions for stellar feedback follow those in \citetalias{li_star_2017} and the subsequent updates in \citetalias{li_star_2018} and \citetalias{brown_testing_2022}. Specifically, we include the injection of thermal energy, turbulence energy, momentum, and metallicity from supernova (SN) explosions, stellar winds, stellar luminosity, and radiation pressure into the surrounding gas cells. 

We incorporate chemical enrichment from the AGB stage of intermediate-mass stars ($1$--$8\Msun$), SNIa from binary systems, and SNII from high-mass stars ($>8\Msun$). We explicitly trace the total yield from these sources, as well as individual important elements described in \S\ref{sec:gas_physics}, using the yield tables from \citet[][for AGB]{ritter_nugrid_2018}, \citet[][for SNIa]{nomoto_single_2018}, and \citet[][for SNII]{kobayashi_galactic_2006}.

While we do not model the energy and momentum feedback from AGB stars, we implement discrete SN explosions to model the energy and momentum feedback from individual SN. For SNIa, we compute the SN rate following \citetalias{brown_testing_2022}. For each SNIa, we directly inject $2\times10^{51}$~erg as 90\% thermal energy and 10\% turbulence energy to the local gas cell. For SNII, we obtain the SN rate assuming the \citet{kroupa_variation_2001} initial mass function. We inject $10^{51}$~erg of energy for each SNII and use the \citet{martizzi_supernova_2015} model to partition the SN remnant energy into the thermal, turbulence, and momentum channels. We boost the momentum feedback from SN remnants by a factor $f_{\rm boost}=3$. The selection of this parameter has been extensively tested by \citetalias{brown_testing_2022}, where $f_{\rm boost}=3$ reproduces the galaxy-scale SFR at $z=5$.

Since the formation process of cluster particles is not instantaneous, the onset of stellar feedback does not occur at a single time. We apply the same hybrid approach as in \citetalias{brown_testing_2022} to determine the timing of the feedback. Specifically, their Eq.~(14) treats the total amount of feedback as a linear combination of the ``birth approach'', where feedback is triggered immediately after the birth\footnote{Since we do not model star cluster formation as an instantaneous process, the terms ``birth'' and ``formation'' have different meanings. We refer to the cluster seeding time as the ``birth'' of the cluster, and to the star formation deactivation time as the ``formation'' time of the cluster.} of cluster particles, and the ``average approach'', where feedback is triggered at the average time of cluster formation,
\begin{equation}
    \tau_{\rm ave}(t)\equiv\frac{\int_0^tt\dot{M}(t)dt}{M(t)}.
    \label{eq:tau_ave}
\end{equation}
The fraction of the ``birth approach'' is given by $f_{\rm birth}=\tau_{\rm spread}/20$~Myr, where the age spread of a cluster particle is defined as
\begin{equation}
    \tau_{\rm spread}(t)\equiv\frac{M(t)}{\left<\dot{M}\right>} = \frac{M^2(t)}{\int_0^t\dot{M}^2(t)dt}
    \label{eq:tau_spread}
\end{equation}
in which $\left<\dot{M}\right>$ is the mass-averaged accretion rate
\begin{equation}
    \left<\dot{M}\right>\equiv\frac{\int_0^t\dot{M}(t)dM}{M(t)} = \frac{\int_0^t\dot{M}^2(t)dt}{M(t)}.
\end{equation}

Unlike \citetalias{brown_testing_2022}, we do not include feedback from hypernovae, as \citetalias{brown_testing_2022} have verified that a hypernova fraction between 0 and 50\% makes little difference to the resulting galaxy and cluster properties.

\newcommand{\FigGrid}{%
\begin{figure*}
    \centering
    \includegraphics[width=\linewidth]{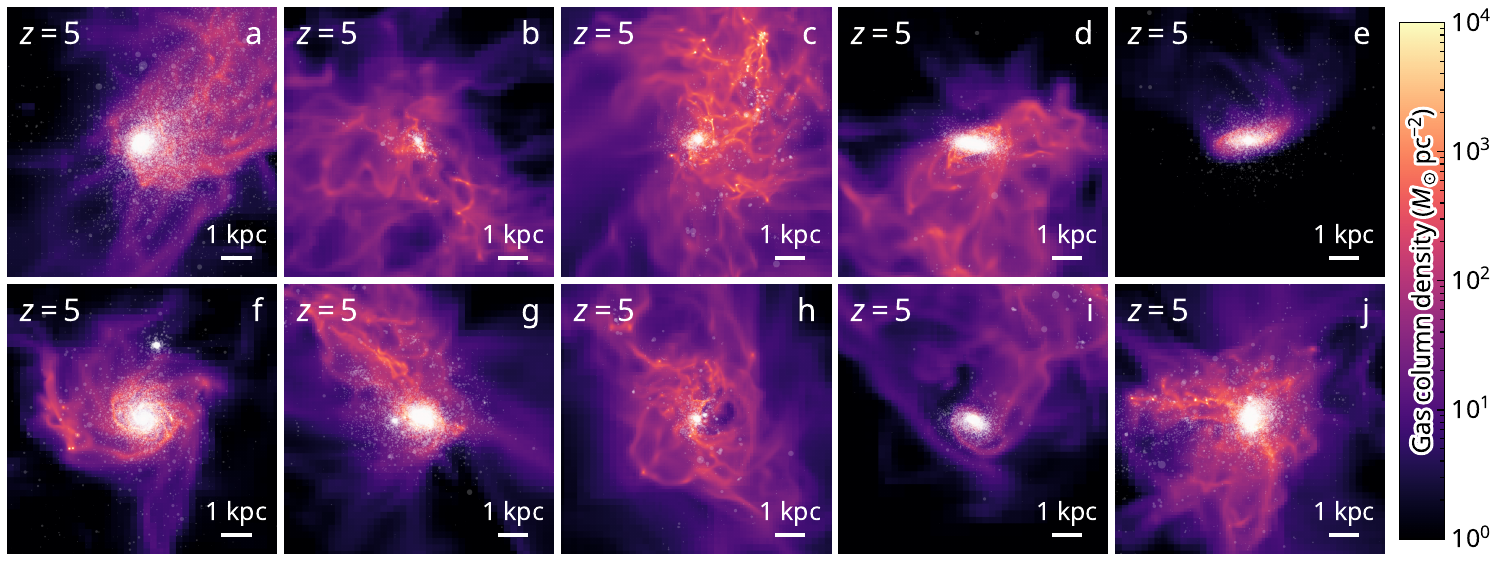}
    \vspace{-1mm}
    \caption{Visualization of gas column density for all central galaxies. Star particles are shown as white circles, whose sizes are proportional to particle masses. The projection direction is along the $z$-axis of simulation coordinates.}
    \label{fig:grid_prj_km_density_z5}
\end{figure*}}
\iflatexml\else\FigGrid\fi

\subsection{Initial conditions}
\label{sec:ic}

We employ a $\Lambda$ Cold Dark Matter model with cosmological parameters from the Planck 2018 results \citep[][TT, TE, EE + lowE + lensing + BAO]{planck_collaboration_planck_2020}: $h = 0.6766$, $\Omega_{\rm m} = 0.3111$ (including neutrino contribution $\Omega_\nu$), $\Omega_{\rm b} = 0.0490$, $\sigma_8 = 0.8102$, and $n_{\rm s} = 0.9665$. The initial density and velocity perturbations are generated from a Gaussian random field, which is characterized by a power-law power spectrum $P(k)\propto k^{-n_{\rm s}}$ coupled with a linear transfer function by \citet{eisenstein_baryonic_1998}.

We first run a low-resolution collisionless simulation in a comoving box with periodic boundary conditions. We set the box side length to $L_{\rm box}=16\ h^{-1}{\rm cMpc}$\footnote{We denote comoving units with the letter ``c''.} with $256^3$ root-level cells. Next, we run the collisionless simulation to $z=0$ and use the \texttt{Rockstar} halo finding algorithm \citep{behroozi_rockstar_2013} implemented by the \texttt{yt\_astro\_analysis} toolkit \citep{turk_yt_2011,smith_yt-projectyt_astro_analysis_2025} to identify halos with $2$--$5$ times the MW's mass at $z=0$. Specifically, we choose five galaxies with $M_{\rm h} = (2\pm 0.5)\times10^{12}\Msun$, three with $M_{\rm h} = (3\pm 0.5)\times10^{12}\Msun$, and two with $M_{\rm h} = (5\pm 0.5)\times10^{12}\Msun$. For the convenience of presenting results, we name these galaxies using Latin letters \textbf{a}, \textbf{b}, \textbf{c}, ..., \textbf{j}, as listed in Table~\ref{tab:galaxies}.

\iflatexml\TabGalaxies\fi

We also use the \texttt{consistent-trees} code \citep{behroozi_gravitationally_2013} to generate merger trees for the halo catalog, which allows us to trace the progenitors of these halos back to $z=3$. Finally, we select all simulation particles within four times the virial radius of the halos at $z=3$ and follow their positions to the beginning of the simulation \citep[similarly to][]{zemp_impact_2012}. Although we analyze the galaxies only down to $z=5$, selecting particles at this later epoch includes more material in the zoom-in region. This conservative choice prevents low-resolution particles from entering the zoom-in region before $z=5$. We use the \texttt{MUSIC} initial condition (IC) generator \citep{hahn_multi-scale_2011} to compute the convex hull of these particles and generate zoom-in ICs with three extra levels of initial refinement in the zoom-in region. Consequently, the initial cell size in the zoom-in region is $L_{\rm zoom}=2^{-3}L_{\rm root}=7.81\ h^{-1}{\rm ckpc}$, corresponding to a DM particle mass in the zoom-in region $M_{\rm DM,zoom}=5.10\times10^4\Msun$.

Similarly to \citetalias{brown_testing_2022}, we apply three refinement criteria to boost the resolution in regions of interest. First, we employ the gas-mass Lagrangian criterion for all levels of refinement, where we refine a cell into $2^3$ daughter cells when the gas mass in this cell exceeds $5M_{\rm DM,zoom}\,\Omega_{\rm b}/(\Omega_{\rm m}-\Omega_{\rm b})=4.77\times10^4\Msun$. Second, for the five deepest levels, we also employ the Jeans criterion to refine any cell larger than twice the local Jeans length. For the remaining levels, we employ the DM mass Lagrangian criterion to refine all cells with DM mass exceeding $25M_{\rm DM,zoom}=1.27\times10^6\Msun$. We vary the maximum refinement levels over time to keep $L_{\rm min}$ between 1.5 and 3~pc after the formation of the first star cluster ($z\lesssim20$). This requires adding an extra level of refinement at $z=14$ and another at 6.5. Note that the finest level is not always reached, as our accretion and feedback prescriptions ``soften'' the mass distribution below $R_{\rm GMC}=20$~pc. In our simulations, around 1\% of dense cells ($n_{\rm H}>100\ {\rm cm^{-3}}$) have size $1.5$--$3$~pc, 16\% have size $3$--$6$~pc, and 72\% have size $6$--$12$~pc at $z=7$. We have also verified that $L_{\rm min}$ between 1.5 and 12 pc does not significantly affect our results as long as $L_{\rm min}<(2/3)R_{\rm GMC}$. 

All galaxies here are more massive systems than we have previously modeled in \citetalias{li_star_2017}, \citetalias{li_star_2018}, and \citetalias{brown_testing_2022}. Moreover, because of the high resolution, our simulations can only cover high-redshift epochs. We therefore progress each galaxy to a target redshift $z=5$, which is sufficient for a meaningful comparison with recent \textit{JWST} observations. In order to explicitly follow the bursty star formation history (SFH) in the early galaxies, we output snapshots with a high cadence. The time lag between adjacent snapshots is kept below $10$~Myr, with a typical value around $1$--$5$~Myr.

Finally, we summarize the numerical and physical parameters used in our simulations in Table~\ref{tab:parameters}. Compared to \citetalias{brown_testing_2022}, major updates are: 
\begin{enumerate}[noitemsep]
    \item Galaxy masses are $2$--$5$ times the mass of the MW.
    \item Finest resolution scale $L_{\rm min}=1.5$--$3$~pc.
    \item Shorter time lag between snapshots of $1$--$5$~Myr.
    \item Prescription for $\epsilon_{\rm ff}$ depends on $\alpha_{\rm vir}$ and ${\cal M}$.
    \item $R_{\rm GMC}=20$~pc, which is allowed to exceed $1.5L_{\rm min}$.
    \item Star formation does not depend on $\rm H_2$ fraction.
    \item Hypernova feedback is turned off.
    \item Boosting parameter $f_{\rm boost}$ is fixed to 3.
    \item Aluminum is included in chemical enrichment.
\end{enumerate}
\iflatexml\TabParams\fi

\newcommand{\FigMassEvol}{%
\begin{figure*}
    \centering
    \includegraphics[width=\linewidth]{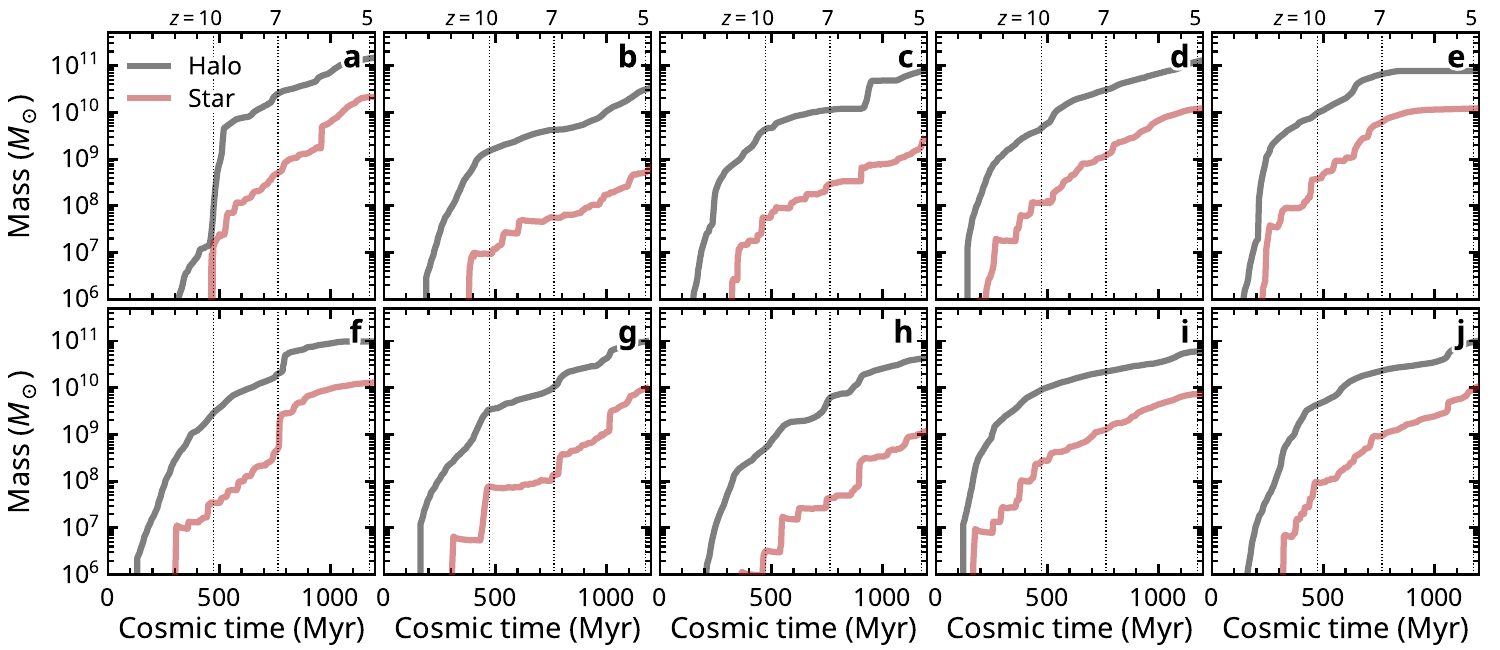}
    \vspace{-1mm}
    \caption{The evolution of halo mass (dark gray curve) and stellar mass (red curve) for each central galaxy. We calculate the mass evolution by back-tracking the main progenitor branch from the last snapshot. Three reference redshifts $z=5$, 7, and 10 are highlighted by vertical lines. Note that the stellar mass can temporarily decrease because it accounts for mass loss due to stellar winds.}
    \label{fig:mass_evolution}
\end{figure*}}
\iflatexml\else\FigMassEvol\fi

\section{Results}
\label{sec:results}

We run the ten ICs to $z=5$, or a cosmic time $\approx1200$~Myr. We then generate halo catalogs and merger trees using \texttt{Rockstar} and \texttt{consistent-trees}. For the remaining analysis, we focus on the central galaxy of each simulation, defined as the galaxy with the highest halo mass $M_{\rm h}$ at the last snapshot. We visualize the ten central galaxies in Fig.~\ref{fig:grid_prj_km_density_z5}, where star clusters are plotted on top of the projection of gas column density. These galaxies develop diverse morphologies, which can be broadly categorized into disks such as galaxy \textbf{f} and irregular (or clumpy) galaxies such as galaxy \textbf{h}. 

\iflatexml\FigGrid\fi

We list the global properties of all central galaxies in Table~\ref{tab:galaxies}. Each galaxy has $M_{\rm h}$ ranging from $3\times10^{10}$ to $1.5\times10^{11}\Msun$ at $z=5$, and a stellar mass $M_\star$ from $5\times10^8$ to $2\times10^{10}\Msun$ within its virial radius. Note that the halo mass at $z=5$ only weakly correlates with the $z=0$ mass in collisionless simulations (which are only used for IC selection, see \S\ref{sec:ic}). This suggests a large variation in each galaxy's halo assembly history. Therefore, our later analyses do not attempt to correlate any high-$z$ properties with $M_{\rm h}(z=0)$.

In Fig.~\ref{fig:mass_evolution}, we further show the evolution of halo mass and stellar mass for the ten central galaxies. The historical values are taken from the main-progenitor branch of the central galaxy in the merger tree. To fix numerical artifacts when running the halo finding algorithm (particularly during mergers), we reset the stellar mass to the previous value if it suddenly jumps/drops by $>0.5$~dex in one snapshot but returns close to the original value at a later snapshot. For the halo mass, we employ a stricter criterion to reset it to the previous value whenever it decreases. Therefore, the central halo mass grows monotonically, and the final halo mass should be regarded as the historical peak. 

The halo mass usually grows smoothly, except for one or two sudden jumps due to mergers. All halos have accumulated a significant amount of mass ($M_{\rm h}\gtrsim10^9\Msun$) as far back as $z=10$, when they started to form stars. The stellar mass evolution, on the other hand, shows many more sudden jumps even when the halo mass shows no evidence of mergers. The stellar mass sometimes stays nearly constant after the jump, or even decreases due to stellar winds. We further analyze such bursty star formation in \S\ref{sec:sf_results}.

\iflatexml\FigMassEvol\fi

\begin{figure*}
    \centering
    \includegraphics[width=\linewidth]{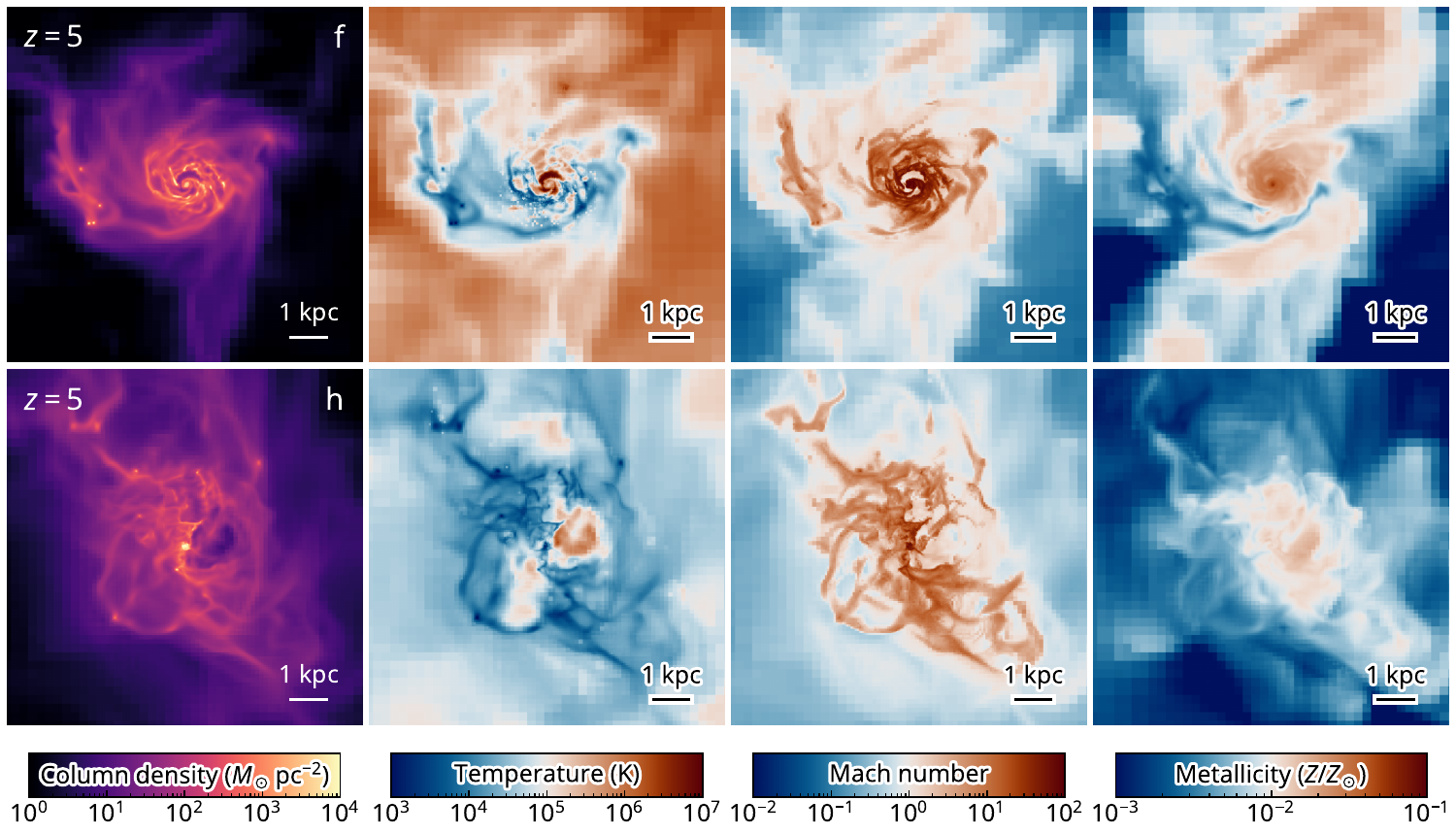}
    \vspace{-1mm}
    \caption{Mass-weighted projections of gas column density, temperature, Mach number, and metallicity for a typical disk galaxy (\textbf{f}, \textit{top row}) and an irregular galaxy (\textbf{h}, \textit{bottom row}).}
    \label{fig:compare_prj_z5}
\end{figure*}

In Fig.~\ref{fig:compare_prj_z5}, we take a closer look at the gas properties of these two galaxies by showing mass-weighted projections of gas temperature, Mach number, and metallicity. We notice that high-density regions generally have relatively low temperature ($T<10^4$~K) and high Mach number (${\cal M}>10$). The densest regions are in the form of GMCs, which tend to have enhanced SFR based on our prescriptions for star formation (\S\ref{sec:sf}). For the disk galaxy \textbf{f}, GMCs emerge in the spiral arms within the inner 1~kpc, likely caused by Toomre instability. The outskirts of the galaxy also form several clouds with significantly lower metallicity. They likely originate from the fragmentation of streams of gas inflows. For the irregular galaxy \textbf{h}, on the other hand, dense GMCs emerge at intersections of gas filaments. We analyze the statistics of these GMCs and their relation to star clusters in \S\ref{sec:clouds_and_clusters}.

\subsection{Star formation}
\label{sec:sf_results}

\begin{figure*}
    \centering
    \includegraphics[width=\linewidth]{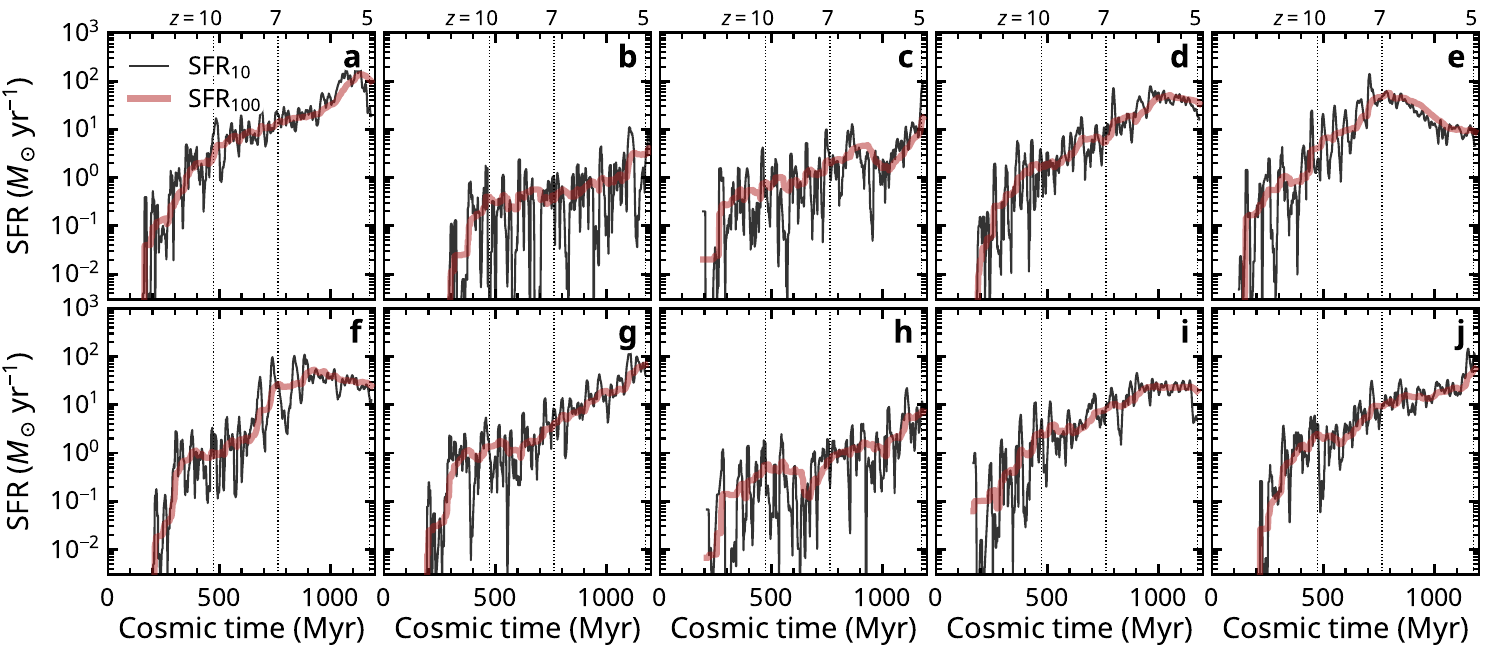}
    \vspace{-1mm}
    \caption{The evolution of SFR averaged over the 10--Myr window (thin black curve) and the 100--Myr window (thick red curve) for each central galaxy. We calculate SFR at cosmic time $T$ by summing the initial mass of star particles formed within a given time window before $T$. Three reference redshifts $z=5$, 7, and 10 are highlighted by vertical lines.}
    \label{fig:sfr_evolution}
\end{figure*}

A noticeable feature of our simulations is the strong burstiness of SFHs (see Fig.~\ref{fig:mass_evolution}). To quantify such burstiness, we show the evolution of SFR for each galaxy in Fig.~\ref{fig:sfr_evolution}. Specifically, we calculate the SFR at cosmic time $T$ as the total initial mass of star particles formed within a given time window prior to $T$ divided by the length of the time window $\Delta T$. Following recent \textit{JWST} observations of high-$z$ galaxies \citep[e.g.,][]{cole_ceers_2025,simmonds_bursting_2025}, we select $\Delta T=10$~Myr and 100~Myr. Observationally, ${\rm SFR}_{10}$ and ${\rm SFR}_{100}$ approximately correspond to rest-frame H$\alpha$ and UV tracers, respectively.

In practice, we directly look at all star particles in the final snapshot and compute the moving-window average of $\tau_{\rm ave}$, see Eq.~(\ref{eq:tau_ave}). This method is not equivalent to taking the time derivative of stellar mass in Fig.~\ref{fig:mass_evolution} since the method here includes star formation in parallel satellite galaxies that later merge with the central galaxy. We adopt this method because of its better time resolution: we update $\tau_{\rm ave}$ every simulation timestep, whereas the derivative method only reaches a resolution comparable to the cadence between snapshots. In addition, the method here only includes stellar mass growth from star formation, while the derivative method captures other forms of growth such as mergers. We have verified that the two methods converge towards the final snapshot.

\begin{figure*}
    \centering
    \includegraphics[width=0.93\linewidth]{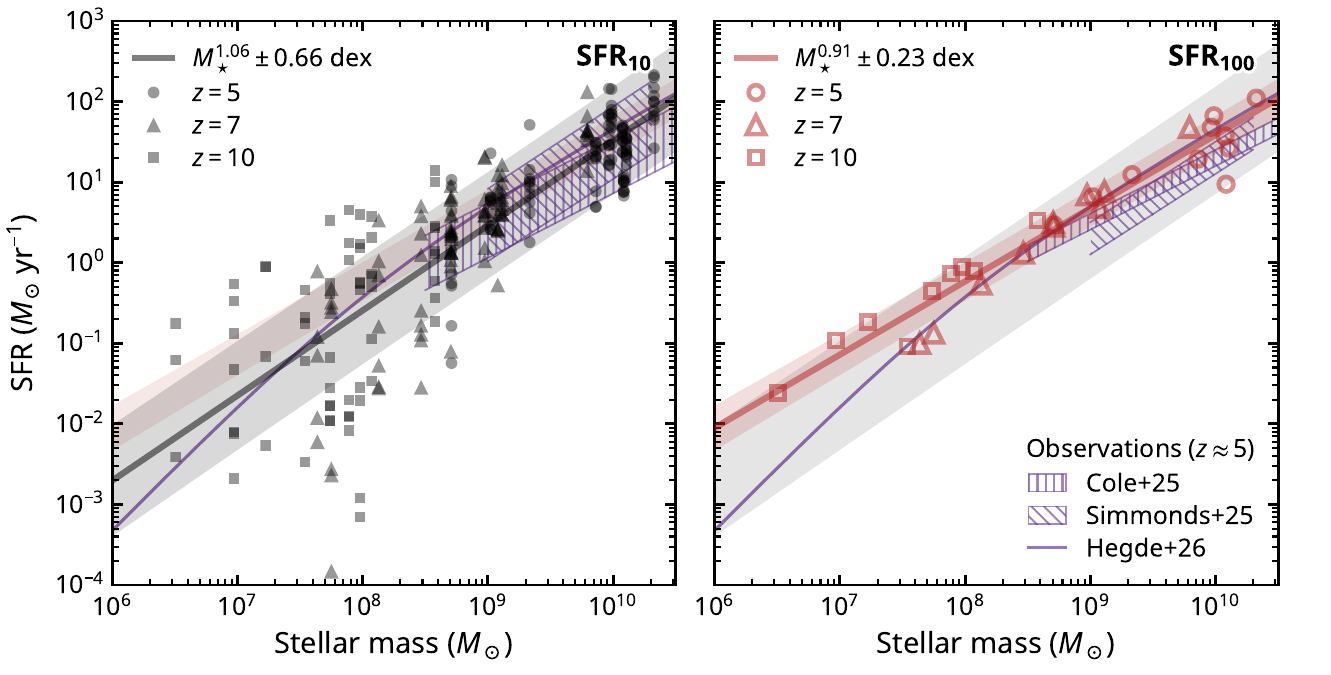}
    \vspace{-1mm}
    \caption{${\rm SFR}_{10}$ (\textit{left}) and ${\rm SFR}_{100}$ (\textit{right}) vs. galaxy stellar mass. We show the ten central galaxies at $z=5$ (circles), 7 (triangles), and 10 (squares) along the main progenitor branch. The best-fit power-law relations are shown with shaded regions representing the scatter. We copy the power-law fit in each panel to the other panel for reference. We also compare with two types of observational relations: 1) power-law fits to SED fitting-based measurements by CEERS \citep{cole_ceers_2025} and JADES \citep{simmonds_bursting_2025} in $M_\star$ ranges where they are reliable, and 2) the galaxy stellar mass function-based ${\rm SFR}$--$M_\star$ relation by \citet{hegde_we_2026}. We only show the fits at $z\approx5$ when our galaxies exceed the detection limit $10^{8-9}\Msun$ of the observational samples.}
    \label{fig:sfr_mstar}
\end{figure*}

Fig.~\ref{fig:sfr_evolution} reveals that both ${\rm SFR}_{10}$ and ${\rm SFR}_{100}$ correlate positively with galaxy stellar mass. In Fig.~\ref{fig:sfr_mstar}, we quantitatively verify this correlation by plotting the SFR as a function of galaxy stellar mass $M_\star$ at three reference redshifts $z=5$, 7, and 10. Here, we calculate SFRs at each redshift by summing the initial masses of star particles in the galaxy at that snapshot (instead of the final one as for Fig.~\ref{fig:sfr_evolution}). This guarantees that only star formation in the central galaxy contributes to the SFR. Specifically, we calculate ${\rm SFR}_{100}$ as the mean SFR in a 100--Myr window before each reference redshift, and we calculate ${\rm SFR}_{\rm 10}$ values for ten 10--Myr segments in the same 100--Myr window. Therefore, we obtain one ${\rm SFR}_{\rm 100}$ value and ten ${\rm SFR}_{\rm 10}$ values for each galaxy.

Interestingly, both ${\rm SFR}_{10}$--$M_\star$ and ${\rm SFR}_{100}$--$M_\star$ relations have similar mean trends, but the scatter of ${\rm SFR}_{10}$ around the mean trend is significantly greater than that of ${\rm SFR}_{100}$. To quantify these trends, we fit a power-law function to our sample using maximum likelihood estimation allowing for intrinsic scatter. The best-fit parameters are
\begin{equation}
    {\rm SFR}_{10}=(2.9\pm0.4\Msun\,{\rm yr^{-1}})\left(\frac{M_\star}{10^9\Msun}\right)^{1.06\pm0.07}
    \label{eq:sfr_10}
\end{equation}
with a scatter $=0.66\pm0.07$~dex, and
\begin{equation}
    {\rm SFR}_{100}=(4.7\pm0.5\Msun\,{\rm yr^{-1}})\left(\frac{M_\star}{10^9\Msun}\right)^{0.91\pm0.05}
    \label{eq:sfr_100}
\end{equation}
with a scatter $=0.23\pm0.04$~dex. The uncertainties are obtained from 500 bootstrap resamples. In practice, we perform a linear fit in logarithmic space, where the intrinsic scatter is described by a lognormal distribution. Therefore, the seemingly lower normalization for ${\rm SFR}_{10}$ is deflated by temporarily quiescent galaxies with extremely low $\log({\rm SFR}_{10})$. Note that we combine different redshift bins to ensure a sufficiently wide mass coverage for a robust fit. However, we have verified that even fitting only the $z=5$ sample yields a consistent result, indicating a weak redshift dependence.

The fitting results in Eqs.~(\ref{eq:sfr_10}) and (\ref{eq:sfr_100}) suggest a near-linear correlation, i.e., the specific SFR (${\rm sSFR}\equiv{\rm SFR}/M_\star$) is close to a constant. This is consistent with recent \textit{JWST} measurements by the Cosmic Evolution Early Release Science \citep[CEERS,][]{cole_ceers_2025} and the \textit{JWST} Advanced Deep Extragalactic Survey \citep[JADES,][]{simmonds_bursting_2025}, which perform SED fitting for high-$z$ galaxies using flexible SFHs. In Fig.~\ref{fig:sfr_mstar}, we compare our results with the $z\approx5$ fits from both works\footnote{In practice, we take the fitting parameters of the $5<z<6$ bin from \citet{cole_ceers_2025}. We directly insert $z=5$ into the \citet{simmonds_bursting_2025} relation, which already parametrizes the redshift dependence.}. We also compare with the $z=5$ parametrization by \citet{hegde_we_2026}, who obtained the ${\rm SFR}$--$M_\star$ relation by matching the observed galaxy stellar mass functions at $z=0.1$--$9$. We choose $z\approx5$ because these measurements are complete only above a relatively high galaxy mass ($M_\star>10^{8.5}\Msun$ for \citealt{cole_ceers_2025} and $M_\star=10^{9}-10^{10.3}\Msun$ for \citealt{simmonds_bursting_2025}), matching the $M_\star$ range of our $z=5$ data. However, choosing a different reference redshift between 5 and 10 does not affect most conclusions because the redshift dependence in these works is weak compared to the intrinsic scatter, in agreement with our prior finding.

In general, our results agree with observations except for several (seeming) discrepancies. First, the ${\rm SFR}_{10}$ of our sample appears to have a larger scatter ($0.66$~dex) than both CEERS and JADES measurements, whose scatter is only $0.4$--$0.5$~dex. This is because our scatter is inflated by the inclusion of low-mass galaxies. If we repeat the power-law fit over the mass range $M_\star>10^{8.5}\Msun$ similar to the observational sample, we obtain a much lower scatter $\approx0.4$~dex. We further analyze the mass dependence of the scatter later in this section. Second, the ${\rm SFR}_{100}$ of our sample is slightly but systematically higher than either CEERS or JADES, but still in close agreement with \citet{hegde_we_2026}, who also noticed such a discrepancy. We do not attempt to address the discrepancy here, but either selection bias or measurement error can potentially affect the inferred ${\rm SFR}$--$M_\star$ relations from SED fitting.

One might argue that Eqs.~(\ref{eq:sfr_10}) and (\ref{eq:sfr_100}) are not physically equivalent, since the ${\rm SFR}_{10}$ sample contains multiple (ten) epochs of the same galaxy. However, by fitting the SFR value only  in the latest 10-Myr window of each galaxy, we get ${\rm SFR}_{\rm 10}\propto M_\star^{0.90\pm0.14}$ with a scatter $=0.56\pm0.11$~dex. Both the slope and scatter are consistent with Eq.~(\ref{eq:sfr_10}) within $1\sigma$. In particular, both scatter values are much larger than that of ${\rm SFR}_{100}$. This likely suggests that the variation of SFR originating from the burstiness of a single galaxy's short-term (10~Myr) star formation dominates the total measured scatter, rather than the galaxy-by-galaxy variation of the long-term (100~Myr) averaged SFR. For the remainder of this work, we refer to the two components as the ``burstiness contribution'' and ``ensemble contribution'', respectively.

\begin{figure}
    \centering
    \includegraphics[width=\linewidth]{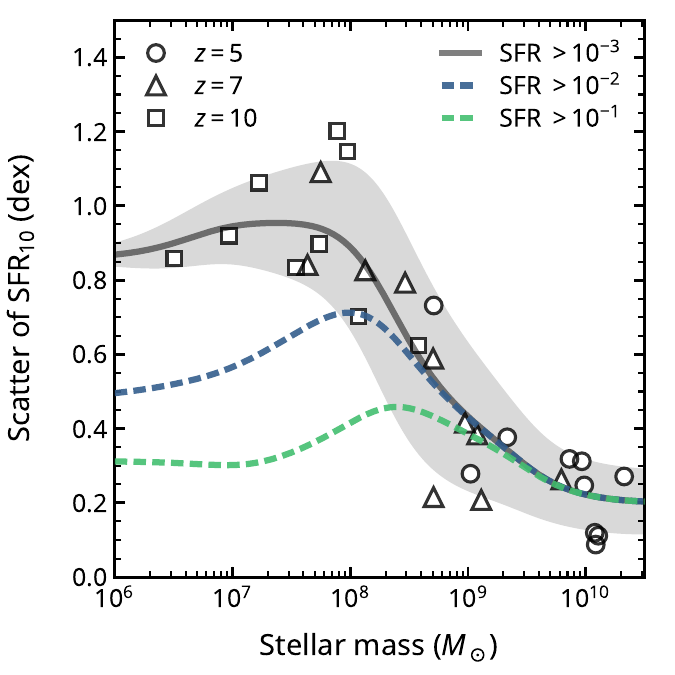}
    \vspace{-1mm}
    \caption{Scatter of ${\rm SFR}_{10}$ (open black markers) and ${\rm SFR}_{100}$ (solid red markers) vs. galaxy stellar mass. We show the ten central galaxies at $z=5$ (circles), 7 (triangles), and 10 (squares) along the main progenitor branch. The scatter is calculated over ten 10-Myr segments in the past 100~Myr from the reference redshift. In addition, we fit a smooth curve using a kernel regression method, with shaded regions representing the local weighted standard deviation. We calculate the scatter only based on segments with ${\rm SFR}_{10}>10^{-3}\Msun\,{\rm yr^{-1}}$. To illustrate the effect of selection bias, we test two more thresholds ${\rm SFR}_{10}>10^{-2}$ and $10^{-1}\Msun\,{\rm yr^{-1}}$ and plot the regression curves of the resulting samples.}
    \label{fig:sfr_burstiness}
\end{figure}

As revealed by the different scatter values when fitting our ${\rm SFR}_{10}$ sample over the full mass range and only for $M_\star>10^{8.5}\Msun$, less massive galaxies (e.g., galaxy \textbf{b}) usually have burstier ${\rm SFR}_{10}$ than more massive galaxies (e.g., galaxy \textbf{j}). To quantify this trend, we plot the logarithmic scatter of ${\rm SFR}_{10}$ as a function of $M_\star$ in Fig.~\ref{fig:sfr_burstiness}. The scatter here only accounts for the burstiness contribution, which is computed for each galaxy as the standard deviation over the past ten 10-Myr segments. We account only for segments with ${\rm SFR}_{10}>10^{-3}\Msun\,{\rm yr}^{-1}$ to exclude quiescent galaxies that are likely undetectable. Note that this threshold is still lower than most current observations. We later discuss the effect of adopting higher thresholds. To aid visual interpretation, we fit a smooth trend to this relation using a kernel regression method \citep{nadaraya_estimating_1964} with a Gaussian kernel, where the bandwidth is fixed to 0.4~dex in $\log M_\star$ space. Varying this bandwidth by a factor of two only weakly affects the median trend. This method also allows us to compute the local weighted standard deviation around the mean trend using the same kernel.

The scatter of ${\rm SFR}_{10}$ increases from about 0.2~dex to about 1~dex when $M_\star$ decreases from $10^{10}\Msun$ to $10^8\Msun$. This trend confirms the qualitative visual insights from Fig.~\ref{fig:sfr_evolution} and Fig.~\ref{fig:sfr_mstar}. We perform a detailed analysis of the origin of burstiness and its mass dependence later in \S\ref{sec:burstiness}. For galaxies with $M_\star=10^{6-8}\Msun$, the scatter appears to plateau at around 1~dex. However, since this plateau is supported by only a few galaxies, it may not reflect the true trend at the low-mass end. 

It is worth noting that the large scatter at $M_\star\lesssim10^8\Msun$ is dominated by quiescent epochs with low $\log{\rm SFR}_{10}$ values. In real observations, these galaxies are faint and are thus less likely to be detected, which may bias the measured scatter. To understand this effect, we employ higher SFR thresholds of ${\rm SFR}_{10}>10^{-2}$ and $10^{-1}\Msun\,{\rm yr}^{-1}$, and compare the resulting trends in Fig.~\ref{fig:sfr_burstiness}. We notice that the plateau quickly drops to about 0.4~dex when employing ${\rm SFR}_{10}>10^{-1}\Msun\,{\rm yr}^{-1}$, while the trend in the high-mass range ($M_\star>10^9\Msun$) remains almost unchanged. The overall scatter thus appears roughly constant, with a varying range even smaller than the galaxy-to-galaxy variation. Therefore, such selection effects may result in distinct interpretations of observational data.

\subsection{Clouds and clusters}
\label{sec:clouds_and_clusters}

In this work, stars neither form in isolation nor are represented by nonphysical star particles. They form in star clusters, which accrete from and interact with their host GMCs under a self-consistent subgrid prescription (see \S\ref{sec:sf}). Therefore, our simulations produce cluster populations with physically meaningful mass functions and age spreads. Here, we analyze such statistics of both clouds and clusters in our simulations.

\begin{figure}
    \centering
    \includegraphics[width=\linewidth]{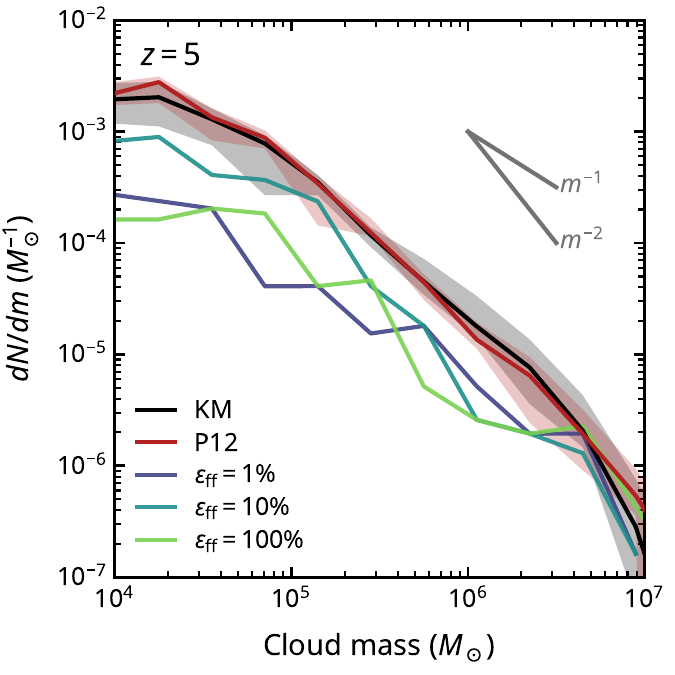}
    \vspace{-1mm}
    \caption{Mass function of dense clouds identified by dendrogram at $z=5$. The median mass function of all galaxies using our default star formation prescription, KM, is shown as the black curve. We also compare with mass functions from other star formation prescriptions: P12 and $\epsilon_{\rm ff}=1\%$, $10\%$, and $100\%$. The latter three are only tested on galaxy \textbf{b}. For visual clarity, we normalize each galaxy's mass function to have the same number as galaxy \textbf{b} for the KM and P12 cases. The $16$--$84$th percentiles of the normalized mass functions are shown as shaded regions.
    }
    \label{fig:cloud_mass_function}
\end{figure}

To characterize the properties of GMCs, we apply the dendrogram algorithm to identify dense gas clouds. The details of the dendrogram algorithm and its parameter selection are given in Appendix~\ref{sec:cloud_finding}. We show the resulting cloud mass function at $z=5$ in Fig.~\ref{fig:cloud_mass_function}, where the overall shapes of mass functions only differ slightly across galaxies. If normalized to the same total number, the number density per unit mass only varies by $0.2$--$0.3$~dex. 

The mass function roughly follows a power-law distribution. We thus perform power-law fits using maximum likelihood estimation. For a power-law distribution $dN/dm\propto m^{\beta}$, the likelihood is given by
\begin{equation*}
    {\cal L}\equiv\prod_{i=1}^{N} \frac{(1+\beta)\,m_i^{\beta}}{m_{\rm max}^{1+\beta} - m_{\rm min}^{1+\beta}}
\end{equation*}
where $m_{\rm min}$ and $m_{\rm max}$ are the boundaries of the fitting range. We also obtain the uncertainty on $\beta$ as the standard deviation over 500 bootstrap resamples of the same clouds. Note that we do not fit the binned histogram, so that the result does not depend on bin widths. To test how well a power law describes the distribution, we compare the cumulative distribution function (CDF) of the sample with that of the fitted model using a one-sample Kolmogorov--Smirnov (KS) test. A small $p$-value ($p_{\rm KS}<0.05$) indicates that the sample is inconsistent with a power law, whereas a large $p$ means either the distribution is consistent with a power law or the sample is too small.

We find that setting $m_{\rm min}=10^4\Msun$ yields a median $p_{\rm KS}=0.004$, which is inconsistent with a power law. Moreover, the mass function below $10^5\Msun$ is sensitive to the dendrogram parameters (see Appendix~\ref{sec:cloud_finding}). We therefore only focus on the mass range $10^{5-7}\Msun$, where the median $p$-value is $0.55$, and the dendrogram results are robust. The resulting slope in this range is $\beta=-1.43\pm0.24$ for all galaxies at $z=5$. A slope between $-2$ and $-1$ indicates that the number of clouds is concentrated towards the low-mass end, while the mass is concentrated towards the high-mass end (in logarithmic bins). Compared to observations of nearby galaxies \citep{hughes_comparative_2013,freeman_varying_2017,rosolowsky_giant_2021}, the slope is typically $\beta=-2$ to $-1.5$, becoming shallower towards the galaxy center where the gas density increases. Our value is slightly shallower but still consistent with these measurements, suggesting that the high-$z$ environment resembles or is even more extreme than the high-density regions in nearby galaxies.

\begin{figure}
    \centering
    \includegraphics[width=\linewidth]{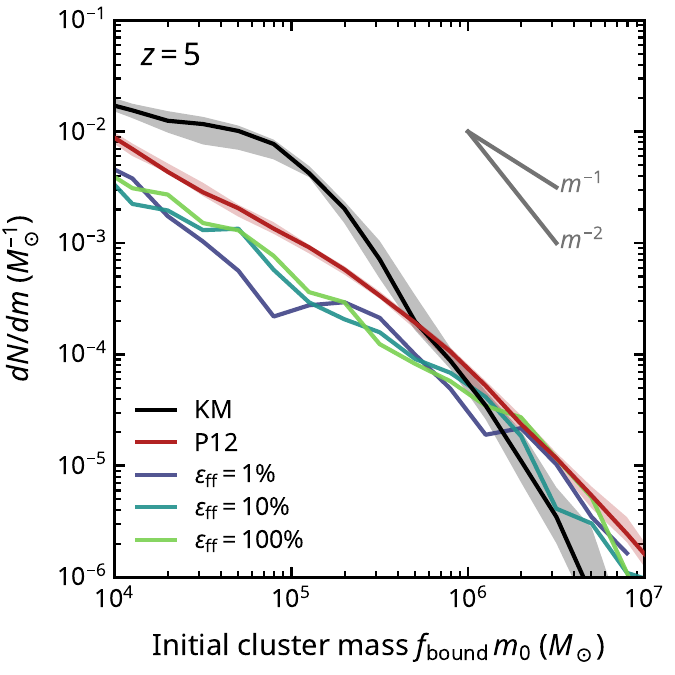}
    \vspace{-1mm}
    \caption{Initial mass function of bound clusters at $z=5$. The plotting schemes are the same as those in Fig.~\ref{fig:cloud_mass_function}.}
    \label{fig:icmf}
\end{figure}

In Fig.~\ref{fig:icmf}, we show the ICMF of bound star clusters formed at or before $z=5$. The cluster mass is defined as the initial mass of a cluster particle multiplied by the initial bound fraction (Eq.~\ref{eq:fbound0}). The mass function is consistent with a power law at the high-mass end but plateaus below $10^5\Msun$. We argue that this plateau is a resolution artifact rather than a physical outcome. The turnover mass of $10^5\Msun$ roughly corresponds to the gas mass within the accretion radius $R_{\rm GMC}=20$~pc with a mean density $n_{\rm H}\approx 100\ {\rm cm}^{-3}$, which is typical for star-forming regions. Less massive clusters should form in smaller clouds, which are not captured by the prescription here. However, high-$z$ observations suggest that star formation in the early galaxies is likely dominated by massive star clusters $>10^5\Msun$ \citep{adamo_bound_2024,fujimoto_primordial_2025,bradac_star_2025,nakane_venus_2026}. Our simulations thus focus on the primary star formation channels in the early galaxies.

We also fit power-law relations to the ICMF using the same approach as for the cloud mass function. Following a similar KS analysis, we find the $p$-value plateaus in the mass range $10^{5.5-6.5}\Msun$. For this mass range, we obtain a slope $\beta=-2.13\pm0.07$. A slope steeper than $-2$ indicates that both number and mass are concentrated towards the low-mass end (in logarithmic bins). This is consistent with the observed $-2$ slope in both nearby galaxies \citep{adamo_star_2020} and the high-$z$ Universe \citep{claeyssens_first_2026,hoyer_star_2026}. Our slope is slightly steeper, likely because our fitting range approaches the exponential cutoff of a Schechter mass function at around $10^7\Msun$ \citep[see also][]{hoyer_star_2026}. In addition, we also find a steeper slope of $\beta\approx-2.7$ for clusters formed in regions with low SFR surface densities ($\Sigma_{\rm SFR}<0.1\Msun\,{\rm yr^{-1}kpc^{-2}}$). This trend is consistent with observations of nearby galaxies and recent simulations, where the slope becomes shallower with increasing $\Sigma_{\rm SFR}$ \citep[e.g.,][]{johnson_panchromatic_2017,messa_young_2018-1,adamo_probing_2015,adamo_star_2020,sike_resolving_2026}.

\begin{figure*}
    \centering
    \includegraphics[width=0.93\linewidth]{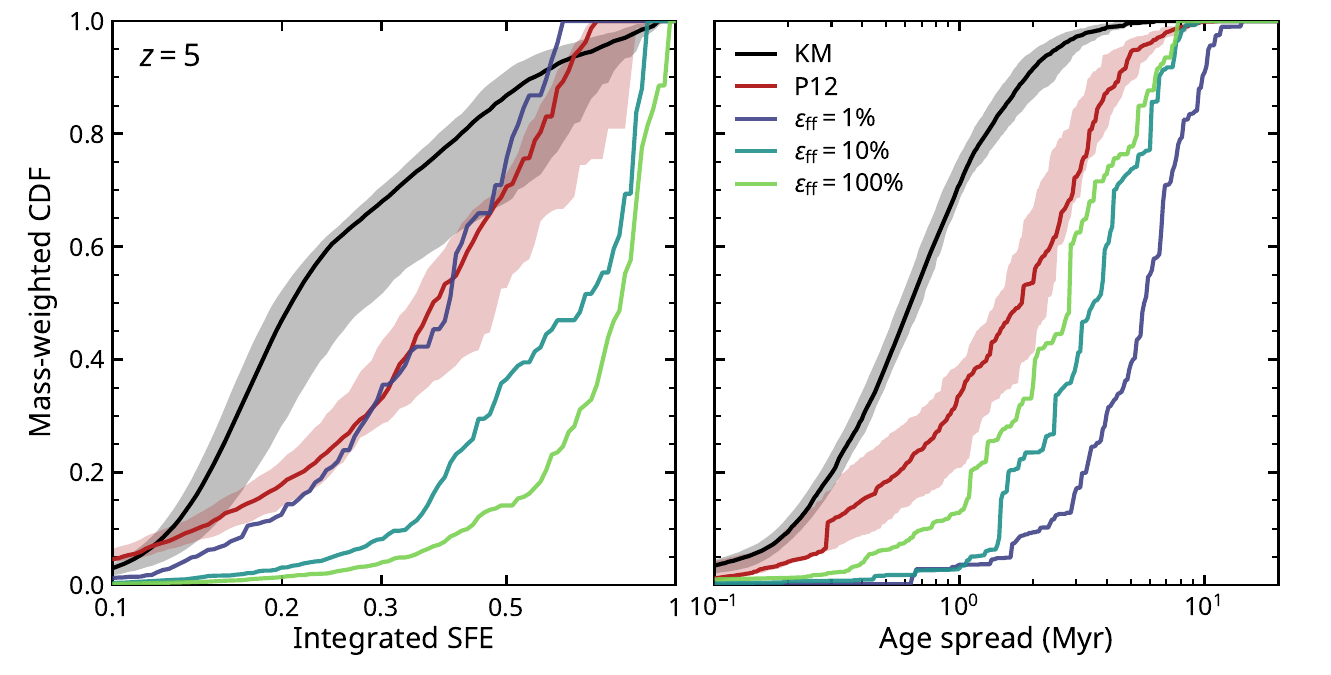}
    \vspace{-1mm}
    \caption{Mass-weighted CDF of integrated SFE ($\epsilon_{\rm int}$, \textit{left}) and cluster age spread ($\tau_{\rm spread}$, \textit{right}). Note that both quantities are calculated for all clusters formed at or before $z=5$ and weighted by the initial cluster mass. The plotting schemes are the same as those in Fig.~\ref{fig:cloud_mass_function}.}
    \label{fig:eps_age_panel}
\end{figure*}

To unveil the fraction of gas clouds converted to stars, we also calculate the integrated SFE, $\epsilon_{\rm int}$, at runtime for each cluster. This value is defined as the cluster particle mass divided by the historical maximum gas mass enclosed in $R_{\rm GMC}$, see \S\ref{sec:sf} and Eq.~(5) of \citetalias{brown_testing_2022}. In the \textit{left panel} of Fig.~\ref{fig:eps_age_panel}, we show the mass-weighted CDF of $\epsilon_{\rm int}$ for all clusters formed at or before $z=5$. We find that the $16$--$84$th percentiles of $\epsilon_{\rm int}$ span $0.14$--$0.44$, with a median of 0.2.

In the \textit{right panel} of Fig.~\ref{fig:eps_age_panel}, we also show the mass-weighted CDF of cluster age spread, $\tau_{\rm spread}$, as defined in Eq.~(\ref{eq:tau_spread}). The age spread also has a narrow range: the $16$--$84$th percentiles are $0.3$--$1.4$~Myr, while the median is 0.6~Myr. This is consistent with most observational expectations \citep[e.g.,][]{kudryavtseva_instantaneous_2012}, in which an age spread $\lesssim1$~Myr is favored.

Finally, we calculate the galaxy-scale CFE, which is defined as the fraction of stellar mass formed in bound star clusters. This is one of the few cluster statistics that can be directly constrained by observations of strongly lensed high-$z$ galaxies \citep{adamo_bound_2024,fujimoto_primordial_2025,bradac_star_2025,nakane_venus_2026}. Here, CFE can be straightforwardly computed as the mass-weighted mean of the initial bound fraction in Eq.~(\ref{eq:fbound0}). However, instead of calculating the CFE for a whole galaxy, we split a galaxy into inner and outer regions whose radial ranges are $0$--$1R_{\rm eff}$ and $1$--$2R_{\rm eff}$, respectively. Here, the effective radius $R_{\rm eff}$ is defined as the stellar half-mass radius, which encloses half of the total stellar mass in a galaxy when projected onto the $X$--$Y$ plane of the simulation coordinate system. This seemingly arbitrary projection direction resembles the random inclination angles in real observations. After the splitting, only regions with a characteristic scale $\sim 300$~pc are considered, comparable to the actual size of a strongly lensed system. 

\begin{figure}
    \centering
    \includegraphics[width=\linewidth]{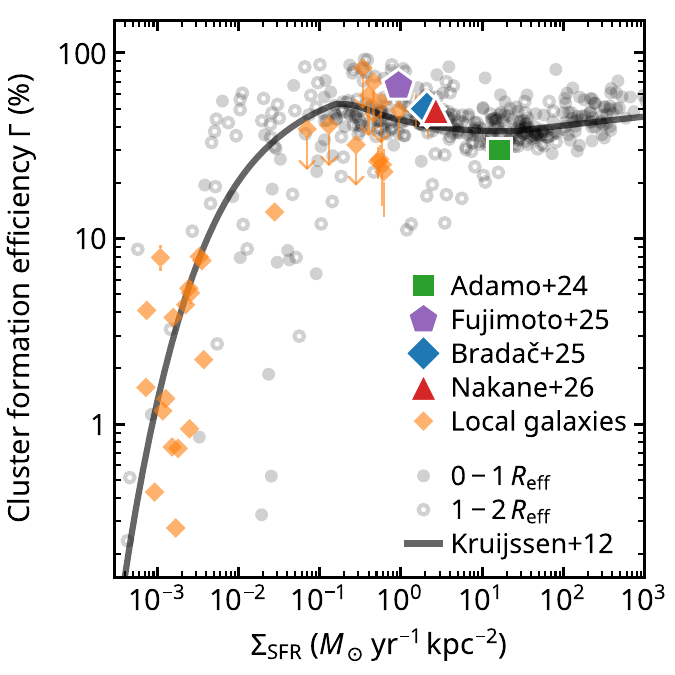}
    \vspace{-1mm}
    \caption{CFE as a function of SFR surface density. Both CFE and SFR are calculated within 10-Myr segments in the past 100~Myr from three reference redshifts: $z=5$, $7$, and $10$. Each galaxy is split into the inner ($0$--$1R_{\rm eff}$, filled circles) and outer ($1$--$2R_{\rm eff}$, open circles) regions. For comparison, we show observational measurements from strongly lensed systems as colored symbols: Cosmic Gems \citep[green cross,][]{adamo_bound_2024}, Cosmic Grapes \citep[purple pentagon,][]{fujimoto_primordial_2025}, Bullet Cluster Arc \citep[blue diamond,][]{bradac_star_2025}, and Misty Moons \citep[red star,][]{nakane_venus_2026}. Local galaxies include M31 and nearby dwarf galaxies at low $\Sigma_{\rm SFR}$ \citep{johnson_panchromatic_2016, cook_acs_2012}, and starburst galaxies at high $\Sigma_{\rm SFR}$ \citep{goddard_fraction_2010, adamo_probing_2011, adamo_star_2020}. In addition, we compare with the theoretical prediction by \citet[][dark gray curve]{kruijssen_fraction_2012}, with the following parameters adjusted from their default values: $\epsilon_{\rm ff}=0.1$, $\epsilon_{\rm core}=1$, and Toomre $Q=0.5$.
    }
    \label{fig:cfe_mstar}
\end{figure}

In Fig.~\ref{fig:cfe_mstar}, we plot the CFE as a function of SFR surface density, $\Sigma_{\rm SFR}$. As in the \textit{left panel} of Fig.~\ref{fig:sfr_mstar}, both the CFE and the SFR are measured in 10-Myr segments over the 100~Myr prior to the reference redshifts $z=5$, $7$, and $10$. We find a positive CFE--$\Sigma_{\rm SFR}$ correlation below $\Sigma_{\rm SFR}\approx 1\Msun\,{\rm yr^{-1}kpc^{-2}}$, in agreement with pre-\textit{JWST} observations of nearby galaxies \citep{johnson_panchromatic_2016,cook_acs_2012,goddard_fraction_2010,adamo_probing_2011,adamo_star_2020}. The analytical model by \citet{kruijssen_fraction_2012} also predicted this correlation: the fraction of gas that reaches a sufficiently high SFE to remain bound after gas expulsion increases with the gas surface density, which grows with $\Sigma_{\rm SFR}$. This was later confirmed by simulations of MW-mass galaxies \citep{li_star_2018}.

However, for high $\Sigma_{\rm SFR}$ above $1\Msun\,{\rm yr^{-1}kpc^{-2}}$, the CFE saturates at around 50\% with a large scatter of $10\%$--$20\%$. This finding is consistent with recent \textit{JWST} observations of lensed galaxies at $z\gtrsim5$, as shown in Fig.~\ref{fig:cfe_mstar}. Interestingly, if we adopt $\epsilon_{\rm ff}=0.1$\footnote{Note that the physical meaning of $\epsilon_{\rm ff}$ in their model is not identical to ours. We thus do not attempt to over-interpret this value.}, $\epsilon_{\rm core}=1$, and Toomre $Q=0.5$ in the model of \citet[][leaving all other parameters at their fiducial values]{kruijssen_fraction_2012}, the resulting CFE--$\Sigma_{\rm SFR}$ relation matches our result. This is because the higher $\epsilon_{\rm ff}$ raises the local SFR so that nearly all stars are initially bound once $\Sigma_{\rm SFR}\gtrsim 1\Msun\,{\rm yr^{-1}kpc^{-2}}$, where almost every star-forming region survives gas expulsion. Beyond this point, the CFE is instead limited by tidal disruption through encounters with dense gas clouds, which strengthens as the environment becomes denser. The joint effect of the two trends flattens the CFE at around 50\%. Therefore, the high CFE in lensed \textit{JWST} galaxies does not require an exotic mode of star formation at high redshift. It naturally arises from the high gas surface densities of these galaxies, which also set their high $\Sigma_{\rm SFR}$ \citep[see also][]{hoyer_star_2026}. Note that our initial bound fraction is calibrated on the high-resolution simulations of \citet[][see \S\ref{sec:sf}]{li_disruption_2019}, which already include the tidal interaction between a young cluster and its natal cloud. This should not be confused with our tidal disruption prescription, Eqs.~(\ref{eq:tidal}) and~(\ref{eq:t_tid}), which describe only the long-term mass loss after gas expulsion.

\section{Discussion}
\label{sec:discussion}

\subsection{Influence of different star formation settings}
\label{sec:eff_models}

In this subsection, we examine the influence of different prescriptions for $\epsilon_{\rm ff}$. The first alternative prescription is the \citet[][P12]{padoan_simple_2012} model, where we use the parametrization by \citet{semenov_nonuniversal_2016},
\begin{equation*}
    \epsilon_{\rm ff}=0.9\exp(-\sqrt{\alpha_{\rm vir}/0.53}\,).
\end{equation*}

We also include three models with constant $\epsilon_{\rm ff}$ fixed to $1\%$, 10\%, and 100\%. To prevent unphysical star formation in gravitationally unbound regions, we set $\epsilon_{\rm ff}=0$ if $\alpha_{\rm vir}>10$.

We rerun the P12 case for nine of the ten galaxies; the run for the most massive one is still in progress. For the constant-$\epsilon_{\rm ff}$ models, we only rerun one of the $M_{\rm h}\approx2\times 10^{12}\Msun$ runs, galaxy \textbf{b}, with the above settings while keeping the other settings the same as in our main simulations. We note that the galaxy-scale SFHs are rather robust: the total stellar mass in the central galaxy at $z=5$ varies within a narrow range $(2.7$--$8.2)\times10^8\Msun$. Such a scatter is much smaller than the galaxy-to-galaxy variation (Table~\ref{tab:galaxies}). As shown in Fig.~\ref{fig:cloud_mass_function}, the cloud mass function also does not depend much on the $\epsilon_{\rm ff}$ settings. Although the three constant-$\epsilon_{\rm ff}$ models have fewer clouds, the slopes of all five mass functions agree with each other within $1\sigma$.

However, although the galaxy-scale star formation and gas properties depend weakly on the star formation prescriptions, the cluster properties are fairly sensitive. By comparing the ICMFs in Fig.~\ref{fig:icmf}, we find that the slopes of P12 and the three constant-$\epsilon_{\rm ff}$ cases are only around $\beta=-1.5$. This is similar to the slope of the cloud mass function, but much shallower than that of the KM prescription. KM's closer agreement with the observed slope of about $-2$ is a key reason we favor it over other prescriptions tested here.

In the \textit{left panel} of Fig.~\ref{fig:eps_age_panel}, we compare the mass-weighted CDF of $\epsilon_{\rm int}$ for the alternative prescriptions. The median $\epsilon_{\rm int}$ is around 0.2 for KM, 0.4 for both P12 and $\epsilon_{\rm ff}=1\%$, and about 0.7 for $\epsilon_{\rm ff}=10\%$ and 100\%. This indicates that the KM case is the least efficient in converting cloud mass to cluster mass. However, if weighted by $\rho^{1.5} L^3$ following \citet[][$\rho$ is gas density, and $L$ is cell size]{semenov_uv-bright_2025}, the mean $\epsilon_{\rm ff}$ is around 40\% in all gas clouds identified by dendrogram, an efficiency exceeded only by the $\epsilon_{\rm ff}=100\%$ case. Therefore, KM's low $\epsilon_{\rm int}$ is not caused by the low SFE per free-fall time.

Another comparison in the \textit{right panel} of Fig.~\ref{fig:eps_age_panel} likely reveals the true cause of KM's low $\epsilon_{\rm int}$. In this figure, we notice that the mass-weighted median of KM's age spread (0.6~Myr) is much shorter than that of the alternative cases, which have a median between 1.5 and 5~Myr. Therefore, KM's star formation is terminated much earlier than in the alternative cases, reducing the integrated SFE. The rapid termination is a direct result of the $\alpha_{\rm vir}$-dependence and ${\cal M}$-dependence. Once star formation ignites, feedback quickly raises both parameters in the cloud, rapidly reducing $\epsilon_{\rm ff}$ to below 1\%. P12, on the other hand, only has the  $\alpha_{\rm vir}$-dependence, placing $\tau_{\rm spread}$ between those of the KM and constant-$\epsilon_{\rm ff}$ cases.

\subsection{Origin of burstiness}
\label{sec:burstiness}

To understand the origin of the burstiness in Fig.~\ref{fig:sfr_burstiness}, we compute the autocorrelation function (ACF) of the SFH. We define the ACF as
\begin{equation}
    1+\xi(\Delta t)\equiv\frac{\langle{\rm SFR}(t)\,{\rm SFR}(t+\Delta t)\rangle}{\langle{\rm SFR}\rangle^2},
    \label{eq:acf}
\end{equation}
where $\Delta t$ is the time lag. For each galaxy, we use the star particles formed within the last 100~Myr before $z=5$, 7, and 10 to compute the ACF. Instead of binning the SFH in time, we estimate Eq.~(\ref{eq:acf}) directly from pairs of star particles. Each pair contributes at a lag equal to the difference between their formation times, weighted by the product of their initial masses. We then normalize the weighted pair counts in each $\Delta t$ bin by those expected for a constant SFR over the same window. To reduce the noise, we stack all galaxies in three bins of galaxy stellar mass: $M_\star=10^{7.5-8.5}\Msun$, $10^{8.5-9.5}\Msun$, and $10^{9.5-10.5}\Msun$. Only particle pairs in the same galaxy are included, so that the ACF is not biased low by uncorrelated pairs across galaxies. Within each mass bin, we rescale the particle masses of each galaxy by their total, so that every galaxy carries equal weight. This prevents the few most star-forming galaxies from dominating the stack.

\begin{figure}
    \centering
    \includegraphics[width=\linewidth]{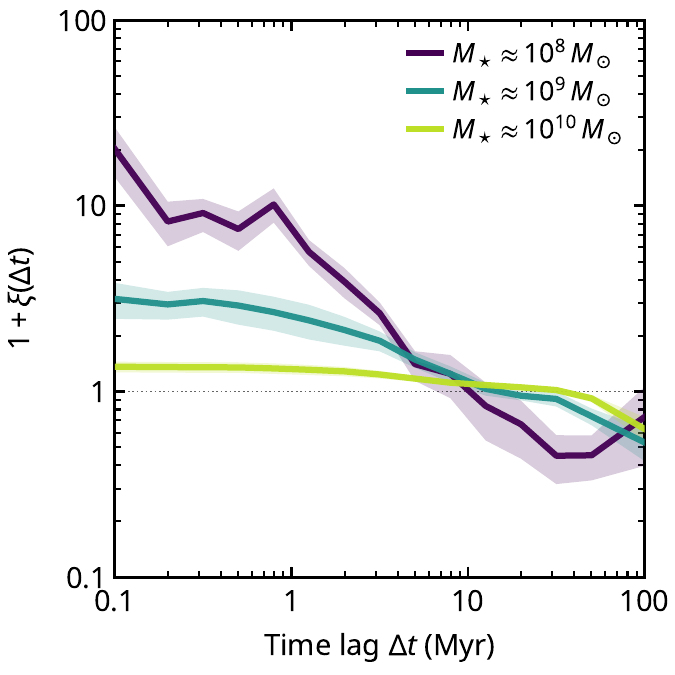}
    \vspace{-1mm}
    \caption{ACF of the SFH for central galaxies with $M_\star=10^{7.5-8.5}\Msun$, $10^{8.5-9.5}\Msun$, and $10^{9.5-10.5}\Msun$ at $z=5$, 7, and 10. Shaded regions show the $16$--$84$th percentile range of 2000 bootstrap resamplings of the galaxies in each bin. The dotted line marks $\xi=0$, i.e., no correlation.}
    \label{fig:cluster_age_acf_mw}
\end{figure}

Fig.~\ref{fig:cluster_age_acf_mw} shows that the ACF depends strongly on $M_\star$. At $\Delta t\lesssim1$~Myr, $\xi$ reaches 10 for $M_\star\approx10^8\Msun$, but only 3 and 0.3 for $M_\star\approx10^9$ and $10^{10}\Msun$, respectively. In all bins, $\xi$ drops below 0.1 at $\Delta t\gtrsim10$~Myr. This suggests that a strong burst usually lasts a few Myr and is followed by a quiescent phase.

The ACF directly reflects the scatter of the SFR. Let ${\rm SFR}_T$ be the SFR averaged over a moving top-hat window of width $T$. The variance of ${\rm SFR}_T/\langle{\rm SFR}\rangle$, denoted as $\sigma_T^2$, is then
\begin{equation}
    \sigma_T^2=\frac{2}{T}\int_0^T\left(1-\frac{\tau}{T}\right)\xi(\tau)\,{\rm d}\tau.
    \label{eq:acf_variance}
\end{equation}
We provide a derivation of this equation in Appendix~\ref{sec:acf_variance}. Since $\xi$ is large only at $\Delta t\lesssim10$~Myr, $\sigma_T^2$ decreases roughly as $1/T$ for longer windows. Therefore, a 100-Myr window averages out most short-term variation. This explains why the scatter of ${\rm SFR}_{10}$ is greater than that of ${\rm SFR}_{100}$ (Fig.~\ref{fig:sfr_mstar}). Moreover, the mass dependence of $\xi$ leads to the increase of the ${\rm SFR}_{10}$ scatter toward low $M_\star$ in Fig.~\ref{fig:sfr_burstiness}.

The excess of the ACF at $\Delta t\lesssim1$~Myr comes from different clusters forming within a few Myr of each other, i.e., clusters form in correlated groups. A low-mass galaxy hosts only a few such groups at a time, so each group causes a large jump in SFR. In contrast, a massive galaxy forms many clusters in independent regions at a time, and their contributions average out. This picture is consistent with the turbulence-regulated star formation discussed by \citet{semenov_uv-bright_2025}. Before a galaxy forms its disk, accretion and mergers drive turbulence across the whole galaxy and cause bursts of star formation on galactic scales. After the disk forms, stellar feedback and disk instabilities drive turbulence on the scale of the disk thickness, which leads to many independent star-forming regions as described above. For example, the burstiness of galaxy \textbf{f} drops suddenly when its disk forms at $z\approx6$ (Fig.~\ref{fig:sfr_evolution}). These authors also suggested that the bursty phase may form more clusters because high $\epsilon_{\rm ff}$ is more common there. Our simulations show the same trend: galaxies with an ${\rm SFR}_{10}$ scatter $>0.5$~dex have $\Gamma\approx65\%$, compared to $\Gamma\approx45\%$ for those with a scatter $<0.5$~dex (measured over the past 100~Myr).

\subsection{Comparison with other simulations}
\label{sec:comparison}

Recently, \citet{thompson_star_2026} studied cluster formation in a cosmological radiation-hydrodynamics zoom-in simulation of a single halo with $M_{\rm h}\approx10^{10}\Msun$ at $z=6$. Their approach differs from ours in three main aspects. First, their clusters are sink particles that accrete the net gas inflow through a sphere of one cell radius, without a prescription for $\epsilon_{\rm ff}$. In contrast, our clusters accrete gas within a fixed $R_{\rm GMC}=20$~pc at a rate set by $\epsilon_{\rm ff}$ (\S\ref{sec:sf}). Second, their finest cell size is $5.7$--$23$~pc, whereas ours is $1.5$--$3$~pc, although most of our dense cells are $6$--$12$~pc (\S\ref{sec:ic}). Third, their galaxy reaches $M_\star\approx2\times10^8\Msun$ at $z=6$, while our ten galaxies reach $10^{9-10}\Msun$ at $z=5$. In terms of both halo mass and stellar mass, their galaxy is similar to galaxy \textbf{b} in our simulations.

Despite these differences, both works find that clusters form rapidly. In their runs with stellar radiation, the median accretion duration is about 1~Myr, and over 90\% of clusters stop accreting before their first SN. This is consistent with our median age spread of 0.6~Myr (Fig.~\ref{fig:eps_age_panel}). Both works also find bursty SFHs, where strong bursts are often followed by quiescent phases (\S\ref{sec:burstiness}). Therefore, rapid cluster formation and bursty star formation appear to be robust outcomes of clustered star formation in the early Universe.

However, the two works find different ICMF slopes. For $dN/dM\propto M^{\beta}$, \citet{thompson_star_2026} obtain $\beta=-1.60$ to $-1.34$ with an exponential cutoff at $M_{\rm c}\approx6\times10^6\Msun$, while we obtain $\beta=-2.13\pm0.07$ from a power-law fit at $10^{5.5-6.5}\Msun$ (Fig.~\ref{fig:icmf}). Several effects may contribute to this difference. First, they fit clusters above $3\times10^3\Msun$, where the slope is more likely affected by numerical resolution. Second, our fit does not include an exponential cutoff, so the curvature near $10^7\Msun$ steepens our slope.  Third, we use the bound mass of clusters, while they use the total stellar mass formed. Finally, the difference may reflect the star formation prescription. Their slopes are similar to those of our P12 and constant-$\epsilon_{\rm ff}$ models ($\beta\approx-1.5$; \S\ref{sec:eff_models}). We favor the KM model because its slope better agrees with the slope of about $-2$ observed for young clusters in nearby galaxies.

\section{Summary}
\label{sec:summary}

In this work, we present the SCARF project, a suite of cosmological zoom-in hydrodynamical simulations of ten early galaxies. We follow these galaxies to $z=5$, when they reach $M_{\rm h}=3\times10^{10}$--$1.5\times10^{11}\Msun$ and $M_\star=5\times10^8$--$2\times10^{10}\Msun$. Stars form in cluster particles that accrete gas from their host GMCs at a rate set by the local $\epsilon_{\rm ff}$, until stellar feedback disrupts the cloud. The finest resolution reaches $1.5$--$3$~pc, and we output snapshots every $1$--$5$~Myr.

At the galaxy scale, both ${\rm SFR}_{10}$ and ${\rm SFR}_{100}$ (SFRs averaged over the past 10 and 100~Myr) scale nearly linearly with $M_\star$ (Fig.~\ref{fig:sfr_mstar}). This nearly constant specific SFR agrees with recent \textit{JWST} measurements by CEERS and JADES. However, the scatter of ${\rm SFR}_{10}$ (0.66~dex) is much larger than that of ${\rm SFR}_{100}$ (0.23~dex). The short-term burstiness depends on mass: the scatter of ${\rm SFR}_{10}$ increases from $0.2$~dex at $M_\star\approx10^{10}\Msun$ to $1$~dex at $10^8\Msun$ (Fig.~\ref{fig:sfr_burstiness}). An ACF analysis of the SFH reveals the same trend (Fig.~\ref{fig:cluster_age_acf_mw}). The burstiness originates from the rapid formation of massive star clusters in correlated groups and their strong feedback on the ISM. We also find that higher SFR detection thresholds flatten this trend, so observational selection may lead to underestimates of the inferred burstiness of low-mass galaxies. 

At the scale of clouds and clusters, the cloud mass function follows a power law with $\beta=-1.43\pm0.24$ at $10^{5-7}\Msun$, close to those in dense regions of nearby galaxies. The ICMF of bound clusters is steeper, with $\beta=-2.13\pm0.07$ at $10^{5.5-6.5}\Msun$, consistent with the observed slope of around $-2$ in nearby galaxies (Fig.~\ref{fig:icmf}). GMCs convert a median of 20\% of their mass into stars, and clusters have a median age spread of only 0.6~Myr (Fig.~\ref{fig:eps_age_panel}). The CFE increases with $\Sigma_{\rm SFR}$ below about $1\Msun\,{\rm yr^{-1}\,kpc^{-2}}$, in agreement with nearby galaxies. Above this value, the CFE saturates at around $50\%$, consistent with \textit{JWST} observations of lensed galaxies at $z\gtrsim5$ (Fig.~\ref{fig:cfe_mstar}).

Galaxy-scale SFHs and cloud mass functions depend only weakly on the $\epsilon_{\rm ff}$ prescription. In contrast, cluster properties are sensitive to it. The P12 and constant-$\epsilon_{\rm ff}$ models produce shallower ICMFs ($\beta\approx-1.5$), higher $\epsilon_{\rm int}$ ($0.4$--$0.7$), and longer age spreads ($1.5$--$5$~Myr). We therefore favor the KM model. Its dependence on $\alpha_{\rm vir}$ and ${\cal M}$ quickly terminates star formation once feedback starts. The recent simulation by \citet{thompson_star_2026} also finds rapid cluster formation, but a shallower ICMF similar to those of our P12 and constant-$\epsilon_{\rm ff}$ models.

Overall, SCARF follows cluster formation together with the growth of high-$z$ galaxies. It reproduces the observed SFR--$M_\star$ relation, the slope of the ICMF, and the high CFE in lensed \textit{JWST} galaxies. SCARF provides a framework for guiding and interpreting observations of high-$z$ galaxies and their star clusters. Our high snapshot cadence resolves the evolution of clouds and clusters in galaxies on Myr timescales, and our realistic cluster populations can be directly compared with growing samples of lensed star clusters.

\begin{acknowledgments}
We thank Feige Wang, Eric Bell, and Bingcheng Jin for insightful discussions. We thank Katya Gozman for valuable technical support in the preparation of Fig.~\ref{fig:cluster_formation_model}. 
Y.C. acknowledges support from the CCAPP fellowship at The Ohio State University. 
Y.C. and O.Y.G. were supported in part through grants from the Space Telescope Science Institute under NASA contract NAS5-03127 for programs JWST-GO-03433 and JWST-AR-08735.
H.L. is supported by the National Key R\&D Program of China No. 2023YFB3002502, the National Natural Science Foundation of China under No. 12373006 and 12533004, and the China Manned Space Program with grant No. CMS-CSST-2025-A10.
M.G. acknowledges financial support from the grants  PID2024-155720NB-I00, CEX2024-001451-M funded by MCIN/AEI/10.13039/501100011033.
AI tools (ChatGPT and Claude) were used to suggest language and figure improvements. We did not use AI tools for developing simulation codes or interpreting scientific conclusions.
\end{acknowledgments}

\software{
ART \citep{kravtsov_adaptive_1997}, \texttt{yt} \citep{turk_yt_2011}, \texttt{NumPy} \citep{harris_array_2020}, \texttt{Matplotlib} \citep{hunter_matplotlib_2007}, \texttt{SciPy} \citep{virtanen_scipy_2020}, \texttt{h5py} \citep{collette_python_2013}, \texttt{astrodendro} \citep{robitaille_astrodendro_2019}, \texttt{prj\_plotter} \citep{chen_ybillchenprj_plotter_2023}
}

\facility{
TACC Stampede3
}

\newcommand{\FigVolume}{%
\begin{figure}
    \centering
    \includegraphics[width=\linewidth]{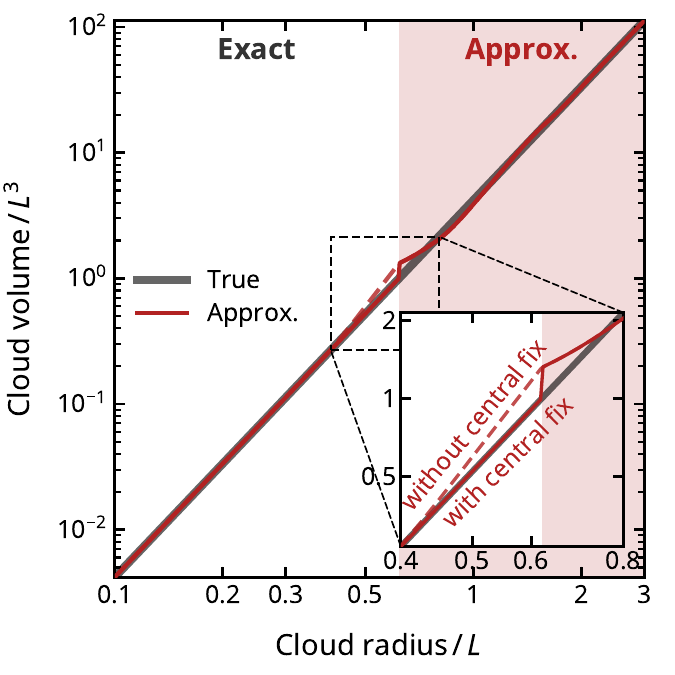}
    \vspace{-1mm}
    \caption{Approximated cloud volume (using the method described in Appendix~\ref{sec:v_intersect}; solid red curve) in a uniform grid of cells as a function of cloud radius. For comparison, we also show the true volume as the gray line. The dashed red curve represents a similar approximation but without the fix for the central cell. For visual clarity, we zoom in to the range $0.4<R_{\rm GMC}/L<0.8$ as an independent sub-panel. The difference between the solid and dashed red curves is maximized in this range.}
    \label{fig:cloud_volume_approx}
\end{figure}}
\iflatexml\else\FigVolume\fi
\newcommand{\FigCloudParams}{%
\begin{figure*}
    \centering
    \includegraphics[width=\linewidth]{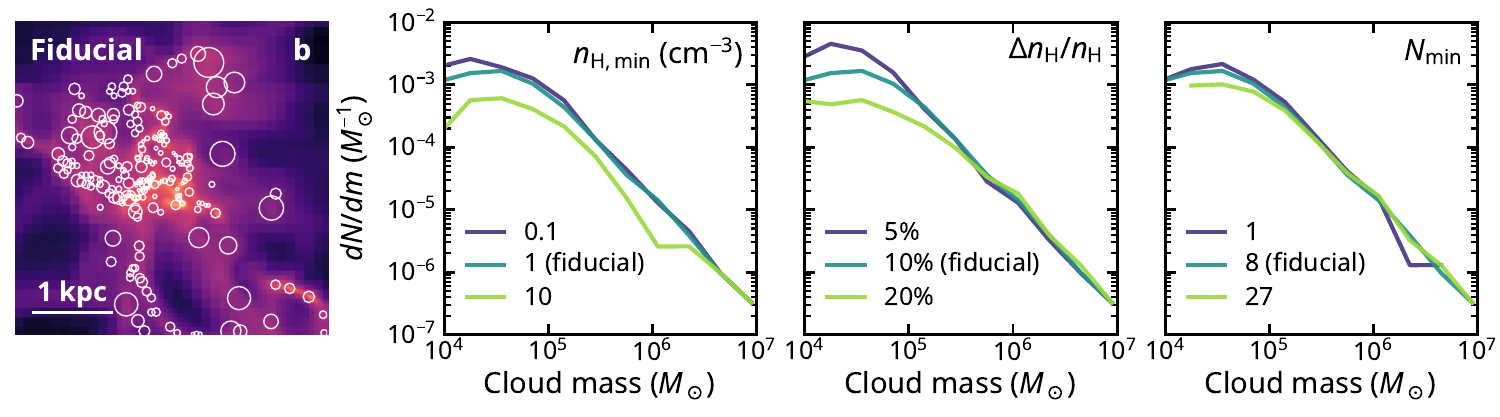}
    \vspace{-1mm}
    \caption{Visualization (\textit{left panel}) and mass functions (\textit{right three panels}) of dense clouds in galaxy \textbf{b} identified by dendrogram with different parameter configurations. The fiducial parameters are $n_{\rm H,min} = 1\ {\rm cm^{-3}}$, $\Delta n_{\rm H}/n_{\rm H} = 10\%$ and $N_{\rm min} = 8$. The radii of the white circles represent the cloud size, i.e., the radius of the equal-volume sphere.}
    \label{fig:cloud_mf_params}
\end{figure*}}
\iflatexml\else\FigCloudParams\fi

\appendix
\vspace{-6mm}

\section{Approximating the intersection volume}
\label{sec:v_intersect}

Since computing the intersection volume between a grid of cubes and a sphere is non-trivial, we approximate $V_{\rm intersect}$ by treating each cell as an equal-volume sphere with radius $R_{\rm cell}\equiv(4\pi/3)^{-1/3}L\approx0.62L$ and analytically calculating the intersection volume between two spheres:
\begin{align*}
    &V_{\rm intersect}(R_{\rm GMC},R_{\rm cell},d)=\frac{\pi}{12d}(R_{\rm GMC}+R_{\rm cell}-d)^2\ \times\\
    &\left[d^2+2d(R_{\rm GMC}+R_{\rm cell})-3(R_{\rm GMC}^2+R_{\rm cell}^2)+6R_{\rm GMC}R_{\rm cell}\right]
\end{align*}
where $d$ is the distance between the centers of the two spheres. This formula is valid only when $|R_{\rm GMC}-R_{\rm cell}|\leq d\leq R_{\rm GMC}+R_{\rm cell}$. Otherwise, we have 
\begin{equation*}
    V_{\rm intersect}=\left\{
    \begin{array}{ll}
        0 & \text{if}\quad d> R_{\rm GMC}+R_{\rm cell} \\
        (4\pi/3) R_{\rm GMC}^3 & \text{if}\quad d< R_{\rm cell}-R_{\rm GMC} \\
        (4\pi/3) R_{\rm cell}^3 & \text{if}\quad d< R_{\rm GMC}-R_{\rm cell} \\
    \end{array}
    \right.
\end{equation*}
Such an approximation is accurate when the GMC is fully enclosed in just one cell's equivalent sphere or the GMC is much larger than a single cell. In practice, the method tends to overestimate the total intersection volume for $L-R_{\rm cell}<R_{\rm GMC}<R_{\rm cell}$ when the GMC starts to touch the neighboring cells' equivalent spheres. Therefore, we only consider the central cell when $R_{\rm GMC}<R_{\rm cell}$ to fix the overestimation. 

We also conduct a test to quantify the error of this method by placing a cloud on a uniform grid of cells. The cloud center is located at the center of one cell, and we vary the cloud radius from $R_{\rm GMC}\ll L$ to $R_{\rm GMC}\gg L$. In Fig.~\ref{fig:cloud_volume_approx}, we compare the approximated GMC volume with the true volume $V_{\rm true}=(4\pi/3) R_{\rm GMC}^3$. With the central cell fix, the approximation exactly matches the true value at $R_{\rm GMC}<R_{\rm cell}$. For $R_{\rm GMC}\geq R_{\rm cell}$, the maximum error is around 30\%, with a typical error $\lesssim 1\%$ for most GMCs in our simulations.

\iflatexml\FigVolume\fi

\section{Cloud identification using dendrogram}
\label{sec:cloud_finding}

In \S\ref{sec:clouds_and_clusters}, we identify GMCs as leaves of a density dendrogram, computed with the \texttt{astrodendro} package \citep{rosolowsky_structural_2008}. We first rasterize gas cells on different refinement levels into a uniform Cartesian grid covering a cube of $\pm 2\ {\rm kpc}$ around the halo center. Here, we set the voxel size to be the finest power-of-two multiple of the smallest gas cell that keeps the grid below $512$ voxels. This translates to about 15~pc at $z=5$. We align the voxel grid with the gas cells so that a cell is either fully enclosed by or fully contains a voxel. Cells at or below the voxel size deposit their masses into the enclosing voxel, whereas larger cells distribute their masses uniformly over all voxels they contain.

Next, we construct the dendrogram by scanning voxels in order of decreasing density. Each local maximum exceeding a threshold $n_{\rm H,min}$ seeds a candidate structure. If two structures meet, we retain the shallower one as an independent leaf only if its peak exceeds the merger level by $\Delta n_{\rm H}$ and it includes at least $N_{\rm min}$ voxels. Otherwise, we merge it with its neighbor. 

For the three parameters described above, we adopt $n_{\rm H,min} = 1\ {\rm cm^{-3}}$, $\Delta n_{\rm H}/n_{\rm H} = 10\%$ and $N_{\rm min} = 8$ as the fiducial configuration. In principle, the voxel size is also a parameter, but we fix it here because varying the voxel size has effects very similar to varying $N_{\rm min}$. The cloud mass is the sum of the voxel masses belonging to the corresponding leaf, and the cloud size is the radius of the equal-volume sphere, $R = (3V/4\pi)^{1/3}$. The requirement $N_{\rm min} = 8$ corresponds to a hard resolution floor of $R \simeq 18.6\,\mathrm{pc}$. In the left panel of Fig.~\ref{fig:cloud_mf_params}, we visualize the cloud-finding result using these parameters on an example galaxy (\textbf{b}). 

\iflatexml\FigCloudParams\fi

To examine the effects of these choices of parameters, we also test other configurations on galaxy \textbf{b} at $z=5$. Specifically, we perform three sets of control experiments, varying  $n_{\rm H,min} = 0.1$, $1$ and $10\ {\rm cm^{-3}}$; $\Delta n_{\rm H}/n_{\rm H} = 5$, $10$ and $20\%$; and $N_{\rm min} = 1$, $8$ and $27$. Each set only varies one parameter while fixing the other parameters at their fiducial values. As shown in the \textit{right three panels} of Fig.~\ref{fig:cloud_mf_params}, although the resulting cloud mass functions can change by up to an order of magnitude at the low-mass end ($m_{\rm GMC}<10^5\Msun$), the high-mass behavior is fairly stable. Since clouds $>10^5\Msun$ account for about 90\% of the total cloud mass, we conclude that the cloud-finding result is insensitive to the choices of dendrogram parameters.

\section{Relating the ACF to the SFR scatter}
\label{sec:acf_variance}

Eq.~(\ref{eq:acf_variance}) relates the ACF to the scatter of the time-averaged SFR. It is a standard result for the variance of a moving average of a stationary process. For the convenience of readers, we derive it here in our notation.

We define the fractional fluctuation of the SFR as $\delta(t)\equiv{\rm SFR}(t)/\langle{\rm SFR}\rangle-1$, which has zero mean. Eq.~(\ref{eq:acf}) thus becomes
\begin{equation*}
    \xi(\Delta t)=\langle\delta(t)\,\delta(t+\Delta t)\rangle.
\end{equation*}

The SFR averaged over a moving window of width $T$ is ${\rm SFR}_T\equiv{\rm SFR}\star W$, where $\star$ denotes convolution and $W$ is a top-hat function of width $T$ and unit area. Its fractional fluctuation is thus $\delta_T=\delta\star W$. The autocovariance of $\delta_T$ is thus
\begin{equation*}
    \begin{aligned}
        \xi_T(\Delta t)&\equiv\langle\delta_T(t)\,\delta_T(t+\Delta t)\rangle\\
        &=\iint W(t_1)\,W(t_2)\,\xi(\Delta t+t_1-t_2)\,{\rm d}t_1\,{\rm d}t_2\\
        &=(K\star\xi)(\Delta t),
    \end{aligned}
\end{equation*}
where 
\begin{equation*}
    K(\tau)\equiv\int W(t)\,W(t+\tau)\,{\rm d}t.
\end{equation*}
For a top-hat window $W$, $K$ is a triangle function,
\begin{equation*}
    K(\tau)=\left\{
    \begin{array}{ll}
        \displaystyle \frac{1}{T}\left(1-\frac{|\tau|}{T}\right) & \text{if}\quad |\tau|<T\\
        0 & \text{if}\quad |\tau|\geq T
    \end{array}
    \right.
\end{equation*}
Therefore, the convolution becomes
\begin{equation*}
    \xi_T(\Delta t)=\frac{1}{T}\int_{-T}^{T}\left(1-\frac{|\tau|}{T}\right)\xi(\Delta t-\tau)\,{\rm d}\tau.
\end{equation*}
By definition, the variance of $\delta_T$ is $\sigma_T^2=\xi_T(0)$. Since $\xi(\tau)=\xi(-\tau)$, we obtain Eq.~(\ref{eq:acf_variance}):
\begin{equation*}
    \sigma_T^2=\frac{2}{T}\int_0^T\left(1-\frac{|\tau|}{T}\right)\xi(\tau){\rm d}\tau.
\end{equation*}

\bibliographystyle{aasjournalv7.1}
\bibliography{references}

\end{document}